\documentclass{article}

\usepackage{arxiv}

\usepackage[utf8]{inputenc}
\usepackage[T1]{fontenc}
\usepackage{url}
\usepackage{amsmath}
\usepackage{amsfonts}
\usepackage{amssymb}
\usepackage{nicefrac}
\usepackage{microtype}
\usepackage{graphicx}
\usepackage[numbers,square,sort]{natbib}
\usepackage{doi}

\usepackage{booktabs}
\usepackage{multirow}
\usepackage{makecell}
\usepackage{array}
\usepackage[table]{xcolor}
\usepackage{adjustbox}

\usepackage{tcolorbox}
\tcbuselibrary{skins}
\usepackage{fvextra}
\usepackage{wrapfig}
\usepackage{caption}

\newtcolorbox{promptframe}{
    enhanced,
    width=\linewidth,
    colback=black!2,
    colframe=black!25,
    boxrule=0.5pt,
    arc=3pt,
    boxsep=0pt,
    left=8pt,
    right=8pt,
    top=8pt,
    bottom=8pt,
    before skip=0pt,
    after skip=0pt
}

\newsavebox{\promptcontent}

\newenvironment{promptbox}[2]{%
    \begin{figure}[p]
        \centering
        \def\promptcaption{#1}%
        \def\promptlabel{#2}%
        \begin{lrbox}{\promptcontent}%
        \begin{minipage}{\linewidth}%
        \begin{promptframe}%
}{%
        \end{promptframe}%
        \end{minipage}%
        \end{lrbox}%
        \adjustbox{
            max totalsize={\linewidth}{0.85\textheight}
        }{\usebox{\promptcontent}}%
        \par
        \expandafter\caption\expandafter{\promptcaption}%
        \label{\promptlabel}%
    \end{figure}%
}

\DefineVerbatimEnvironment{prompttext}{Verbatim}{
    fontsize=\small,
    fontfamily=tt,
    breaklines=true,
    breakanywhere=true,
    breakautoindent=false,
    breaksymbolleft={},
    breaksymbolright={},
    xleftmargin=0pt,
    xrightmargin=0pt
}

\usepackage{hyperref}

\definecolor{groupgray}{RGB}{238,238,238}
\definecolor{oursgray}{RGB}{244,244,244}
\definecolor{baselinegray}{RGB}{130,130,130}

\title{WaveRL: Reinforcement Learning for Expressive Speech Distillation in Large Audio Language Models}

\author{
    \makebox[\textwidth][c]{%
        \normalfont\mdseries\large
        Tianle Liang\textsuperscript{1}
        \enspace
        Chong Deng\textsuperscript{2}
        \enspace
        Yifu Chen\textsuperscript{1}
        \enspace
        Shengpeng Ji\textsuperscript{1}
    }
    \\[3pt]
    \makebox[\textwidth][c]{%
        \normalfont\mdseries\large
        Yijun Chen
        \enspace
        Jingyu Lu\textsuperscript{1}
        \enspace
        Qian Chen\textsuperscript{2}
        \enspace
        Xiangang Li\textsuperscript{2}
    }
    \\[3pt]
    \makebox[\textwidth][c]{%
        \normalfont\mdseries\large
        Xiaoda Yang\textsuperscript{1}
        \enspace
        Changhao Pan\textsuperscript{1}
        \enspace
        Yangzhuo Li
        \enspace
        Fan Zhuo\textsuperscript{1}
        \enspace
        Zhou Zhao\textsuperscript{1,\(\dagger\)}
    }
    \\[9pt]
    \normalfont\mdseries\normalsize
    \textsuperscript{1}\,Zhejiang University
    \quad
    \textsuperscript{2}\,Token Foundry, Alibaba Group
}

\date{}

\renewcommand{\headeright}{}
\renewcommand{\undertitle}{}
\renewcommand{\shorttitle}{WaveRL}

\hypersetup{
    pdftitle={WaveRL},
    colorlinks=true,
    linkcolor=blue,
    citecolor=blue,
    urlcolor=blue
}

\makeatletter
\renewcommand{\paragraph}{
  \@startsection{paragraph}{4}{\z@}%
    {0.5ex \@plus 0.1ex \@minus 0.1ex}%
    {-0.6em}%
    {\normalfont\normalsize\bfseries}
}
\makeatother

\begin{document}

\maketitle
\begingroup
\renewcommand{\thefootnote}{\(\dagger\)}
\footnotetext{Corresponding author.}
\endgroup

\begin{abstract}
Large Audio Language Models (LALMs) must not only generate semantically correct responses but also produce natural, appropriate, and expressive speech. However, compared with specialized text-to-speech (TTS) models, current LALMs still lag in acoustic expressiveness. Transferring specialized TTS capabilities to LALMs is therefore an important direction for improving speech expressiveness. On-policy distillation (OPD) offers a promising approach to this transfer by leveraging teacher feedback on the student's outputs. However, conventional token-level OPD relies on compatible output representations between teacher and student models. Since LALMs and specialized TTS models often employ different speech tokenizers and codebook structures, directly matching their output distributions is challenging. We propose \textbf{WaveRL}\footnote{Project page: \url{https://mm-speech.github.io/WaveRL/}}, a reinforcement learning framework that uses waveforms as a common interface to distill expressive speech generation capabilities from specialized TTS models into LALMs without requiring shared speech vocabularies or explicit token alignment. Specifically, WaveRL decodes student-generated speech into waveforms and encodes them using a frozen TTS teacher. Given the response text and target expressive conditions, the teacher computes the candidate speech's conditional log likelihood as an acoustic reward. We combine this reward with semantic rewards and speech quality constraints, and employ Group Relative Policy Optimization (GRPO) to optimize the student policy. Experiments on Fun-Audio-Chat-8B and StepAudio2-mini show relative improvements of 8.4\% and 9.1\% in VStyle Overall, and 5.6\% and 4.4\% in EchoMind VES, respectively, over their respective base models. VoiceBench results further show that WaveRL largely preserves general speech understanding and interaction capabilities while improving speech expressiveness.
\end{abstract}


\section{Introduction}
\label{sec:introduction}
Large Audio Language Models (LALMs)~\citep{tongyifunteam2026funaudiochattechnicalreport,wu2025stepaudio2technicalreport,kimiteam2025kimiaudiotechnicalreport} must not only understand users' speech and generate semantically correct responses, but also convey emotions, tone, and communicative intent through natural speech ~\citep{arora2026landscapespokenlanguagemodels,ji2024wavchatsurveyspokendialogue}. Unlike text interaction, the quality of speech interaction depends not only on what is said but also on how it is expressed. The same textual content can convey substantially different communicative effects through variations in emotion, prosody, speaking rate, and emphasis. Therefore, speech expressiveness is an important factor in improving the interaction quality of LALMs~\citep{zhan2025vstylebenchmarkvoicestyle,li2026wavbenchbenchmarkingreasoningcolloquialism}. Despite significant progress in speech understanding~\cite{Peng_2026} and generation\citep{huang2025stepaudioaqaafullyendtoendexpressive}, current LALMs still lag behind specialized TTS models~\citep{hu2026qwen3ttstechnicalreport,du2025cosyvoice3inthewildspeech,li2026indextts25technicalreport} in overall acoustic expressiveness. In particular, specialized TTS models have demonstrated strong capabilities in controllable speech generation, producing speech with diverse emotions and speaking styles based on text and expressive instructions~\citep{yang2023instructttsmodellingexpressivetts}. These specialized TTS models provide an important source of external knowledge for improving the expressiveness of LALMs. Therefore, how to distill the speech generation capabilities of specialized TTS models into LALMs while preserving their original speech understanding and interaction capabilities remains a central problem.

Several approaches can be considered for transferring expressive capabilities from specialized TTS models to LALMs. A straightforward approach is Supervised Fine Tuning (SFT) using high quality speech demonstrations generated by a teacher model. However, SFT relies primarily on offline demonstrations and cannot readily provide feedback tailored to outputs generated by the student's current policy. Fine tuning on specific expressive tasks also raises concerns about preserving general interaction capabilities. In contrast, OPD~\citep{agarwal2024onpolicydistillationlanguagemodels,gu2026minillmonpolicydistillationlarge} allows the student to generate outputs using its own policy before receiving supervision from an external teacher, enabling feedback directly on student generated samples. On-Policy Self Distillation (OPSD)~\citep{zhao2026selfdistilledreasoneronpolicyselfdistillation,Penaloza2026PrivilegedID} further exploits a model's latent capabilities by constructing teacher supervision from additional privileged information. However, it still relies on the student's own knowledge and generation capabilities, making it difficult to incorporate the external acoustic knowledge of independent specialized TTS models.

Applying OPD between specialized TTS models and LALMs requires addressing the incompatibility of their output representations~\citep{boizard2025crosstokenizerdistillationuniversallogit}. In text model distillation, teacher and student models can sometimes share a tokenizer or establish correspondence through token mapping, enabling token-level probability distribution matching~\citep{wan2024knowledgefusionlargelanguage}. In speech generation, however, LALMs and specialized TTS models often employ different speech tokenizers and generation architectures~\citep{guo2025recentadvancesdiscretespeech}. The same waveform may be encoded into token sequences with different lengths, codebook structures, and temporal resolutions~\citep{zhang2024speechtokenizerunifiedspeechtokenizer,ji2025wavtokenizerefficientacousticdiscrete,mousavi2025discreteaudiotokenssurvey}. Consequently, conventional token-level probability matching cannot be directly applied to these heterogeneous models. Although existing studies have explored cross-tokenizer distillation~\citep{sun2026simctrecoveringlostsupervision,singh2026crosstokenizerllmdistillationbytelevel,niu2026breakingtokenizerbarrieronpolicy}, differences in multi-codebook prediction and temporal structures further complicate direct alignment in speech generation. Thus, the native token-level distributions of specialized TTS models cannot be directly used to guide LALM speech generation.

To address this challenge, we propose \textbf{WaveRL}, a reinforcement learning framework that distills expressive speech generation capabilities from specialized TTS teachers into LALMs. WaveRL converts the conditional likelihood of student generated speech under a frozen TTS teacher into acoustic rewards and optimizes the student's generation policy through GRPO~\citep{Guo_2025}. Specifically, the student generates response text and corresponding speech tokens from the user's speech, which are decoded into a waveform using its native speech decoder. The frozen TTS teacher then re-encodes the waveform using its own speech tokenizer and computes the conditional log likelihood of the candidate speech through teacher forcing, conditioned on the generated response text and target expressive conditions. We further introduce silence-aware normalization over valid positions to aggregate position-level scores into a candidate-level acoustic reward. Semantic rewards and speech quality constraints are incorporated to ensure response correctness and speech quality. GRPO then optimizes the student policy based on the relative rewards of multiple candidates generated for the same input. Unlike conventional distillation methods that directly match teacher and student token distributions, WaveRL transfers the teacher's conditional generation knowledge through reinforcement learning without requiring shared speech tokenizers or explicit token alignment. After training, the student retains its native speech generation architecture and performs inference without the external TTS teacher.

We evaluate WaveRL on two LALMs, Fun-Audio-Chat-8B and StepAudio2-mini, using VStyle, EchoMind, VoiceBench, and Seed-TTS-Eval. Experimental results show that, compared with their respective base models, WaveRL improves VStyle Overall by 8.4\% and 9.1\%, respectively, and EchoMind Vocal Empathy Score (VES) by 5.6\% and 4.4\%, respectively. Furthermore, evaluations on VoiceBench demonstrate that WaveRL largely preserves the models' general speech understanding and interaction capabilities while improving speech expressiveness. These results demonstrate the effectiveness of leveraging specialized TTS teacher feedback through reinforcement learning to enhance the speech expressiveness of LALMs.

Our contributions are summarized as follows.

\begin{itemize}
    \item \textbf{A reinforcement learning framework for expressive speech distillation.}
    We propose WaveRL, a reinforcement learning framework that uses specialized TTS models as external teachers and distills their speech generation capabilities into LALMs through reward driven policy optimization.

    \item \textbf{A waveform based teacher reward mechanism.}
    We use waveforms as a common interface between heterogeneous speech representations and derive acoustic rewards from the conditional likelihood of a frozen TTS teacher. By incorporating silence aware normalization over valid positions, semantic rewards, and speech quality constraints, WaveRL optimizes the student through GRPO without requiring explicit token alignment.

    \item \textbf{Empirical validation across different LALM architectures.}
    We evaluate WaveRL on Fun-Audio-Chat-8B and StepAudio2-mini using multiple benchmarks for speech expressiveness and general speech capabilities, demonstrating its potential to improve speech expressiveness while preserving general interaction capabilities.
\end{itemize}


\section{Related Work}
\label{sec:related_work}

Recent studies have explored various approaches to enhancing the speech expressiveness of LALMs. MCLP~\citep{ren2026evaluatingrewardinglalmsexpressive} introduces mean continuation log-probability as a reinforcement learning reward to improve stylistic consistency in role-play speech generation, while SA-SLM~\citep{wang2026bridgingmodelthinksspeaks} employs expressive intent modeling and self-reward optimization to bridge the gap between semantic understanding and acoustic realization. Meanwhile, X-OPD~\citep{cao2026xopdcrossmodalonpolicydistillation} transfers general capabilities from text-based teachers to speech language models through cross-modal on-policy distillation, while X$^3$-OPD~\citep{fu2026x3opddistillingreasoninglarge} further extends this paradigm to audio-grounded reasoning. However, both approaches rely on compatible textual token representations between Qwen3 teachers and Qwen3-Omni students, limiting their direct distillation supervision to the textual output space rather than acoustic speech generation. In contrast, WaveRL focuses on transferring acoustic expressive capabilities from specialized TTS models to LALMs. By using waveforms as a common interface between heterogeneous speech representations, WaveRL derives acoustic rewards from the conditional likelihood of a frozen TTS teacher, enabling knowledge transfer through reinforcement learning without requiring shared speech tokenizers or explicit token alignment.


\begin{figure}[t]
    \centering
    \includegraphics[width=\linewidth]{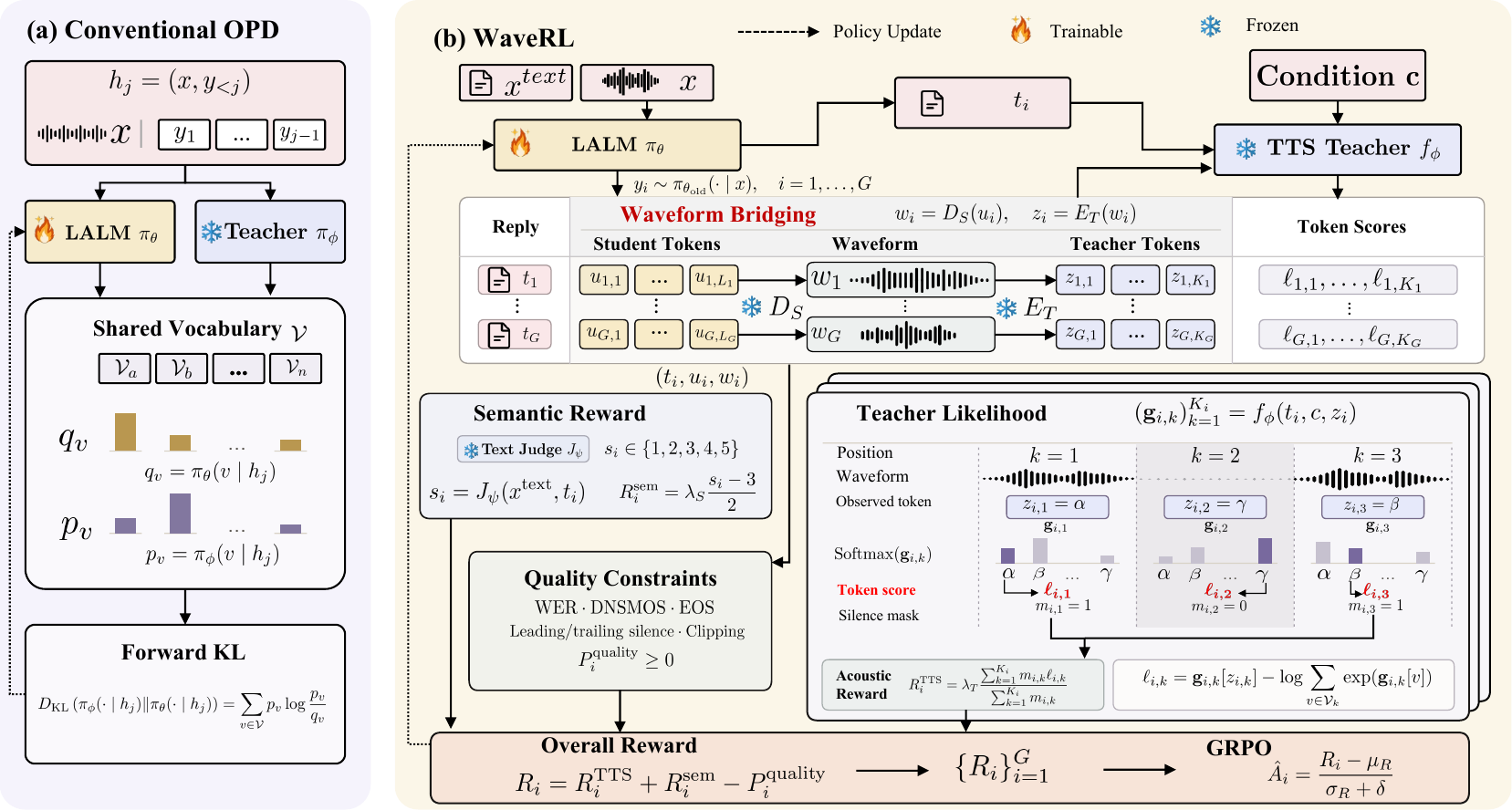}
    \caption{
    Overview of WaveRL and its comparison with conventional
    token level OPD. WaveRL bridges heterogeneous speech
    representations through waveforms and obtains token level
    conditional log probabilities from a frozen TTS teacher.
    The scores are aggregated with silence masking to construct
    an acoustic reward. Together with semantic rewards and speech
    quality constraints, GRPO optimizes the student policy without
    requiring explicit token alignment.
    }
    \label{fig:waverl}
\end{figure}

\section{Method}
\label{sec:method}

We propose \textbf{WaveRL}, a reinforcement learning framework
that distills expressive speech generation capabilities from
specialized TTS models into LALMs. WaveRL uses waveforms to
bridge heterogeneous speech representations and derives acoustic
rewards from the conditional generation likelihood of a frozen
TTS teacher. These rewards are combined with semantic rewards
and speech quality constraints to optimize the student policy
through GRPO. An overview of WaveRL is presented in
Figure~\ref{fig:waverl}.

\subsection{Problem Formulation}

Let $\mathcal{D}$ denote the training dataset, where each sample
consists of a user speech input $x$, its textual representation
$x^{\mathrm{text}}$, and an optional expressive condition $c$.
We denote the student LALM by $\pi_\theta$ and the frozen TTS
teacher by $f_\phi$, parameterized by $\theta$ and $\phi$,
respectively.

Given an input $x$, we sample $G$ candidate responses
$y_i \sim \pi_{\theta_{\mathrm{old}}}(\cdot \mid x)$ for
$i=1,\ldots,G$, where $\pi_{\theta_{\mathrm{old}}}$ denotes
the sampling policy. Each response $y_i$ consists of a text
sequence $t_i$ and a speech token sequence $u_i$.
The student generates responses conditioned on $x$, while
$x^{\mathrm{text}}$ and $c$ are used for reward computation.
This formulation accommodates both parallel and interleaved
generation of text and speech tokens.

\subsection{Waveform Bridging and Acoustic Reward}
\label{sec:acoustic_reward}

\paragraph{Waveform Bridging.}

Let $D_S$ denote the speech decoder of the student and $E_T$
denote the speech tokenizer of the teacher. We decode the
speech tokens generated by the student into a waveform and
encode it into the speech representation of the teacher,

\begin{equation}
    w_i = D_S(u_i), \qquad z_i = E_T(w_i).
    \label{eq:waveform_bridging}
\end{equation}

Here, $w_i$ denotes the generated waveform and $z_i$ denotes
its representation in the speech space of the teacher.
By using the waveform as a common interface, WaveRL enables
the teacher to evaluate the generated speech without requiring
shared speech vocabularies or explicit token alignment.

\paragraph{Teacher Likelihood Scoring.}

Given the response text $t_i$, the expressive condition $c$,
and the speech representation $z_i$, we use teacher forcing
to obtain the logits of the frozen TTS teacher,

\begin{equation}
    (\mathbf{g}_{i,k})_{k=1}^{K_i}
    = f_\phi(t_i,c,z_i),
    \label{eq:teacher_logits}
\end{equation}

where $K_i$ denotes the total number of speech prediction
units and $\mathbf{g}_{i,k}$ denotes the logit vector for
the target token $z_{i,k}$. Each prediction is conditioned
on the response text, the expressive condition, and the
observed speech tokens permitted by the native causal
structure of the teacher. When $c$ is unavailable, the
expressive condition is omitted.

Let $\mathcal{V}_k$ denote the full output vocabulary of
the corresponding prediction head, with
$\mathbf{g}_{i,k}\in\mathbb{R}^{|\mathcal{V}_k|}$.
The conditional log probability assigned to the observed
target token $z_{i,k}$ is computed as

\begin{equation}
    \ell_{i,k}
    =
    \mathbf{g}_{i,k}[z_{i,k}]
    -
    \log\sum_{v\in\mathcal{V}_k}
    \exp(\mathbf{g}_{i,k}[v]).
    \label{eq:teacher_log_probability}
\end{equation}

Here, $\mathbf{g}_{i,k}[v]$ denotes the logit corresponding
to token $v$. The resulting score is the negative cross
entropy evaluated at the observed target token.

For teachers with multiple codebooks, each token from
each codebook is treated as an individual prediction unit.
Given $L_i$ speech frames and $C_T$ scored codebooks per
frame, the total number of prediction units is $K_i=L_iC_T$.
The scoring follows the native generation structure of
the teacher, and only speech tokens obtained from the
generated waveform are included as scoring targets. The specific scoring implementations for Qwen3-TTS and
CosyVoice3 are described in Appendix~\ref{app:teacher}.

\paragraph{Silence Masking and Reward Normalization.}

Silent regions may contain easily predictable speech tokens
that artificially increase the average likelihood without
improving speech expressiveness. We therefore exclude
regions of silence with high confidence from reward
aggregation.

Let $\mathcal{Q}_i$ denote the union of silent intervals
identified from waveform $w_i$ using short term root mean
square energy, and let $F_{i,k}$ denote the approximate
temporal interval associated with prediction unit $k$.
For nonempty intervals, we define the silence coverage ratio
as $\gamma_{i,k}=|F_{i,k}\cap\mathcal{Q}_i|/|F_{i,k}|$,
where $|\cdot|$ denotes temporal duration.

Given a coverage threshold $\tau_{\mathrm{sil}}$,
the binary mask is defined as
$m_{i,k}=\mathbb{I}[\gamma_{i,k}<\tau_{\mathrm{sil}}]$,
where $\mathbb{I}[\cdot]$ denotes the indicator function.
Prediction units without valid temporal intervals receive
a mask value of zero. Tokens associated with the same
temporal frame share the same mask across codebooks.

We define the acoustic reward as

\begin{equation}
    R_i^{\mathrm{TTS}}
    =
    \lambda_T
    \frac{\sum_{k=1}^{K_i}m_{i,k}\ell_{i,k}}
         {\sum_{k=1}^{K_i}m_{i,k}},
    \label{eq:acoustic_reward}
\end{equation}

where $\lambda_T$ denotes the acoustic reward weight.
The normalization operates over retained prediction units
rather than temporal frames, accommodating teachers with
different codebook structures. Candidates with insufficient
valid prediction units are treated as invalid.

Silence masking is applied only during reward aggregation,
while the original speech context is preserved during
teacher scoring. The resulting reward serves as a proxy
for the compatibility of the generated speech with the
response text and expressive condition under the teacher
distribution. The detailed silence detection procedure and masking
hyperparameters are provided in
Appendix~\ref{app:silence_masking}.

\subsection{Reward Formulation}

\paragraph{Semantic Reward.}

The acoustic reward evaluates speech conditioned on its
response text but does not assess the correctness of the
response to the user request. We therefore employ a frozen
text language model $J_\psi$ to evaluate the correctness,
relevance, and completeness of the generated response.

Given the user request $x^{\mathrm{text}}$ and response
text $t_i$, the judge assigns a score
$s_i=J_\psi(x^{\mathrm{text}},t_i)$, where
$s_i\in\{1,2,3,4,5\}$. The semantic reward is defined as
$R_i^{\mathrm{sem}}=\lambda_S(s_i-3)/2$, where
$\lambda_S$ denotes the semantic reward weight. Additional details of the semantic reward are provided
in Appendix~\ref{app:semantic_reward}.

\paragraph{Speech Quality Constraints.}

We introduce additional penalties to discourage undesirable
speech generation behaviors. Specifically, we use word error
rate (WER) to measure the consistency between the generated
response text and spoken content, and DNSMOS to constrain
basic audio quality. We further penalize excessive leading
and trailing silence, missing speech termination tokens,
and waveform clipping.

We denote the corresponding nonnegative penalties by
$P_i^{\mathrm{WER}}$, $P_i^{\mathrm{MOS}}$,
$P_i^{\mathrm{sil}}$, $P_i^{\mathrm{EOS}}$, and
$P_i^{\mathrm{clip}}$, respectively. The overall quality
penalty $P_i^{\mathrm{quality}}$ is the sum of these five
components. Each penalty becomes zero when its corresponding
quality requirement is satisfied. The detailed formulations and hyperparameters are
provided in Appendix~\ref{app:quality_constraints}.

\paragraph{Overall Reward.}

For a valid candidate $y_i$, the overall reward is defined as

\begin{equation}
    R_i
    =
    R_i^{\mathrm{TTS}}
    +
    R_i^{\mathrm{sem}}
    -
    P_i^{\mathrm{quality}}.
    \label{eq:overall_reward}
\end{equation}

Invalid candidates receive a separate negative reward that
overrides the regular reward components. The validity criteria and corresponding reward values
are specified in Appendix~\ref{app:invalid_candidates}. For experiments
without semantic supervision, we omit the semantic judge
and set $R_i^{\mathrm{sem}}=0$.

\subsection{Policy Optimization}

We employ Group Relative Policy Optimization (GRPO) to optimize the student policy.
Given the rewards $\{R_i\}_{i=1}^{G}$ of candidates generated
for the same input, we compute the relative advantage as
$\hat{A}_i=(R_i-\mu_R)/(\sigma_R+\delta)$, where $\mu_R$
and $\sigma_R$ denote the mean and population standard
deviation of the group rewards, and $\delta$ is a small
constant for numerical stability.

Let $a_{i,j}$ denote the $j$th sampled action of candidate
$y_i$, $h_{i,j}$ denote its generation context, and $N_i$
denote the number of actions involved in policy optimization.
We define the policy ratio as
$\rho_{i,j}(\theta)=
\pi_\theta(a_{i,j}\mid h_{i,j})/
\pi_{\theta_{\mathrm{old}}}(a_{i,j}\mid h_{i,j})$
and its clipped counterpart as
$\bar{\rho}_{i,j}(\theta)=
\operatorname{clip}(\rho_{i,j}(\theta),
1-\varepsilon,1+\varepsilon)$,
where $\varepsilon$ denotes the clipping threshold.

Following GRPO, we maximize the objective

\begin{equation}
    \mathcal{J}(\theta)
    =
    \mathbb{E}\left[
    \frac{1}{G}\sum_{i=1}^{G}
    \frac{1}{N_i}\sum_{j=1}^{N_i}
    \left(
        \min(\rho_{i,j}\hat{A}_i,\bar{\rho}_{i,j}\hat{A}_i)
        -
        \beta\mathcal{K}_{i,j}
    \right)
    \right].
    \label{eq:grpo_objective}
\end{equation}

The expectation is taken over training samples from
$\mathcal{D}$ and candidate groups sampled from
$\pi_{\theta_{\mathrm{old}}}$. Here, $\mathcal{K}_{i,j}$
denotes the sampled KL penalty relative to the frozen
initial student policy $\pi_{\mathrm{ref}}$, and $\beta$
controls the strength of regularization. Further details of policy optimization and parameter
update configurations are provided in
Appendix~\ref{app:training}.

\section{Experiments}
\label{sec:experiments}

\subsection{Experimental Setup}
\label{sec:experimental_setup}

\paragraph{Training Data.}

Our training data primarily consists of acoustic
instructions and samples for expressive speech
generation, covering emotional expression, empathetic
interaction, speaking styles, and expressive
instruction following. We construct textual acoustic
instructions and select expressive samples from
UltraVoice~\citep{tu2026ultravoicescalingfinegrainedstylecontrolled}, which are subsequently synthesized into
speech with IndexTTS-2.5~\citep{li2026indextts25technicalreport}. We additionally incorporate
internally constructed general conversation samples,
along with a small proportion of samples from GSM8K~\citep{cobbe2021trainingverifierssolvemath},
SciQ~\citep{welbl2017crowdsourcingmultiplechoicescience}, and ARC~\citep{clark2018thinksolvedquestionanswering}, to maintain diversity in semantic tasks.
Since our objective is to improve speech expressiveness
rather than acquire additional world knowledge or
reasoning capabilities, most training samples focus
on acoustic and expressive speech generation.
Detailed data statistics and construction procedures
are provided in Appendix~\ref{app:data}.

\paragraph{Student and Teacher Models.}

We select two LALMs with distinct speech generation
paradigms as student models: Fun-Audio-Chat-8B
~\citep{tongyifunteam2026funaudiochattechnicalreport},
which employs separate generation heads for text and
speech, and StepAudio2-mini
~\citep{wu2025stepaudio2technicalreport}, which generates
interleaved text and speech tokens. We employ two frozen
TTS teachers, Qwen3-TTS-12Hz-1.7B-CustomVoice~\citep{hu2026qwen3ttstechnicalreport} and
Fun-CosyVoice3-0.5B-2512~\citep{du2025cosyvoice3inthewildspeech}, which adopt multiple codebooks
and a single sequence of speech tokens, respectively.
These model configurations enable us to evaluate WaveRL
across different LALM architectures and heterogeneous
speech representations.

\paragraph{Evaluation Benchmarks.}

We primarily evaluate speech expressiveness using VStyle~\citep{zhan2025vstylebenchmarkvoicestyle}
and EchoMind~\citep{zhou2026echomindinterrelatedmultilevelbenchmark}. VStyle evaluates acoustic attribute control,
expressive instruction following, role play, and implicit
empathy. On EchoMind, we report EmoAlign and VES, together with NISQA and DNSMOS for speech
quality. To examine whether optimizing speech expressiveness
leads to degradation in general capabilities, we evaluate
the trained models on VoiceBench~\citep{chen2024voicebenchbenchmarkingllmbasedvoice}, which covers spoken
question answering, reasoning, instruction following,
safety, and general conversational abilities. We report
the Overall score by averaging the nine benchmark scores
after converting them to a common scale of 100. We further
evaluate speech intelligibility using WER on the English subset of Seed-TTS-Eval~\citep{anastassiou2024seedttsfamilyhighqualityversatile}, which contains
1,088 samples. We follow the official evaluation prompts
and metric definitions of the corresponding benchmarks.
Additional evaluation details are provided in
Appendix~\ref{app:evaluation}.

\paragraph{Baselines.}

We compare WaveRL with the original LALMs, cascaded
generation systems, and several representative post
training methods. We denote the original LALMs without
additional training as \textbf{Base}. For cascaded
generation, denoted as \textbf{Base + Qwen3-TTS}, we
replace the native speech output of the base model with
speech synthesized by Qwen3-TTS using the generated
response text.

For supervised fine tuning, we consider two settings
that differ in the source of response text. In
\textbf{SFT (Self-Text)}, we use the base LALM to generate
response text for each training input. In
\textbf{SFT (LLM-Text)}, we employ a stronger text language
model, Qwen3.8-27B~\citep{yang2025qwen3technicalreport}, to generate responses given the textual
representation of the training inputs. In both settings,
Qwen3-TTS synthesizes the corresponding speech, and the
resulting text and speech responses are used as supervised
training targets.

For reinforcement learning, we employ conventional GRPO
with Qwen3-Omni~\citep{xu2025qwen3omnitechnicalreport} as a multimodal reward model, denoted as
\textbf{GRPO (Discrete Reward)}. The reward model evaluates
both the semantic content and acoustic expression of
generated responses using discrete scores from 1 to 5.

For knowledge distillation, we implement conventional
token level On Policy Distillation using CosyVoice3 as
the teacher, denoted as \textbf{OPD (CV3)}. Since direct
distribution matching requires compatible speech
representations, this comparison is conducted only on
Fun-Audio-Chat-8B, which shares a compatible speech
vocabulary with CosyVoice3.

We additionally evaluate
\textbf{w/o Semantic Reward}, a variant of
WaveRL that removes the semantic reward while retaining
the acoustic reward and speech quality constraints. We also include four proprietary LALMs as external
references, namely
GPT-Audio\footnote{\url{https://developers.openai.com/}},
Qwen-Audio-3.0-Realtime-Plus and
Qwen3.5-Omni-Plus\footnote{\url{https://bailian.console.aliyun.com/}},
and StepAudio-2.5-Realtime\footnote{\url{https://platform.stepfun.ai/}}.
Detailed baseline implementations and training
configurations are provided in
Appendix~\ref{app:baselines}.

\begin{table}[t]
\caption{Evaluation results on VStyle, EchoMind,
and Seed-TTS-Eval.}
    \label{tab:expressive-results}

    \centering
    \small
    \setlength{\tabcolsep}{3pt}
    \renewcommand{\arraystretch}{1.2}

    \begin{adjustbox}{max width=\linewidth}
    \begin{tabular}{@{}l ccccc cccc c@{}}
        \toprule

        \multirow{2}{*}{\textbf{Model}}
        & \multicolumn{5}{c}{\textbf{VStyle}}
        & \multicolumn{4}{c}{\textbf{EchoMind}}
        & \textbf{Seed-TTS-Eval} \\

        \cmidrule(lr){2-6}
        \cmidrule(lr){7-10}
        \cmidrule(l){11-11}

        & \textbf{Acous.}
        & \textbf{Instr.}
        & \textbf{Role Play}
        & \textbf{Empathy}
        & \textbf{Overall}
        & \textbf{NISQA}
        & \textbf{DNSMOS}
        & \textbf{EmoAlign}
        & \textbf{VES}
        & \textbf{WER $\downarrow$} \\

        \midrule

        \rowcolor{groupgray}
        \multicolumn{11}{l}{\textbf{Closed-source Models}} \\
        \midrule

        GPT-Audio
        & 3.79 & 4.24 & 3.56 & 4.91 & 4.12
        & 4.82 & 3.49 & 42.04 & 3.90
        & 3.08 \\

        Qwen-Audio-3.0-Realtime-Plus
        & 3.74 & 4.40 & 3.89 & 4.97 & 4.25
        & 4.75 & 3.35 & 29.11 & 3.73
        & 1.65 \\

        Qwen3.5-Omni-Plus
        & 2.86 & 2.90 & 2.92 & 4.72 & 3.35
        & 4.37 & 3.47 & 30.08 & 3.69
        & 2.03 \\

        StepAudio-2.5-Realtime
        & 2.82 & 2.59 & 3.01 & 4.80 & 3.31
        & 4.50 & 3.29 & 23.48 & 4.25
        & 2.83 \\

        \midrule

        \rowcolor{groupgray}
        \multicolumn{11}{l}{\textbf{Fun-Audio-Chat-8B}} \\
        \midrule

        \textcolor{baselinegray}{Base}
        & \textcolor{baselinegray}{3.46}
        & \textcolor{baselinegray}{3.53}
        & \textcolor{baselinegray}{3.42}
        & \textcolor{baselinegray}{4.86}
        & \textcolor{baselinegray}{3.82}
        & \textcolor{baselinegray}{4.45}
        & \textcolor{baselinegray}{3.38}
        & \textcolor{baselinegray}{35.80}
        & \textcolor{baselinegray}{4.11}
        & \textcolor{baselinegray}{2.00} \\

        \textcolor{baselinegray}{Base + Qwen3-TTS}
        & \textcolor{baselinegray}{3.76}
        & \textcolor{baselinegray}{3.85}
        & \textcolor{baselinegray}{3.81}
        & \textcolor{baselinegray}{4.97}
        & \textcolor{baselinegray}{4.10}
        & \textcolor{baselinegray}{4.38}
        & \textcolor{baselinegray}{3.26}
        & \textcolor{baselinegray}{38.70}
        & \textcolor{baselinegray}{4.22}
        & \textcolor{baselinegray}{2.21} \\

        SFT (Self-Text)
        & 3.62 & 3.71 & 3.45 & 4.75 & 3.88
        & 4.37 & 3.31 & 35.44 & 4.21
        & 2.09 \\

        SFT (LLM-Text)
        & 3.61 & 4.06 & 3.60 & \textbf{4.96} & 4.06
        & 4.36 & 3.29 & 34.74 & 4.24
        & 2.24 \\

        GRPO (Discrete Reward)
        & 3.69 & 3.72 & \textbf{3.80} & 4.94 & 4.04
        & 4.44 & 3.36 & 34.74 & 4.11
        & 2.20 \\

        OPD (CV3)
        & 3.38 & 3.58 & 3.47 & 4.90 & 3.83
        & 4.51 & 3.40 & 34.92 & 4.15
        & 2.33 \\

        w/o Semantic Reward
        & 3.66 & 3.65 & 3.70 & 4.91 & 3.98
        & 4.60 & \textbf{3.43} & 40.28 & 4.19
        & 1.96 \\

        \rowcolor{oursgray}
        \textbf{Ours}
        & \textbf{3.87}
        & \textbf{4.21}
        & 3.59
        & 4.89
        & \textbf{4.14}
        & \textbf{4.62}
        & \textbf{3.43}
        & \textbf{42.48}
        & \textbf{4.34}
        & \textbf{1.89} \\

        \midrule

        \rowcolor{groupgray}
        \multicolumn{11}{l}{\textbf{StepAudio2-mini}} \\
        \midrule

        \textcolor{baselinegray}{Base}
        & \textcolor{baselinegray}{3.27}
        & \textcolor{baselinegray}{3.16}
        & \textcolor{baselinegray}{2.19}
        & \textcolor{baselinegray}{4.20}
        & \textcolor{baselinegray}{3.20}
        & \textcolor{baselinegray}{4.85}
        & \textcolor{baselinegray}{3.35}
        & \textcolor{baselinegray}{29.55}
        & \textcolor{baselinegray}{4.05}
        & \textcolor{baselinegray}{1.76} \\

        \textcolor{baselinegray}{Base + Qwen3-TTS}
        & \textcolor{baselinegray}{3.73}
        & \textcolor{baselinegray}{3.88}
        & \textcolor{baselinegray}{2.61}
        & \textcolor{baselinegray}{4.39}
        & \textcolor{baselinegray}{3.65}
        & \textcolor{baselinegray}{4.24}
        & \textcolor{baselinegray}{3.11}
        & \textcolor{baselinegray}{44.06}
        & \textcolor{baselinegray}{4.13}
        & \textcolor{baselinegray}{2.19} \\

        SFT (Self-Text)
        & 3.25 & 3.37 & 2.11 & 4.55 & 3.32
        & 4.77 & 3.29 & \textbf{30.34} & 3.98
        & 1.83 \\

        SFT (LLM-Text)
        & 3.15 & 3.26 & 2.69 & \textbf{4.66} & 3.44
        & 4.80 & 3.35 & 28.94 & 4.15
        & 1.84 \\

        GRPO (Discrete Reward)
        & 3.10 & 3.23 & 2.67 & 4.48 & 3.37
        & \textbf{4.88} & \textbf{3.38} & 28.85 & 4.02
        & 1.99 \\

        w/o Semantic Reward
        & 3.14 & 3.22 & 1.85 & 2.40 & 2.65
        & 4.84 & 3.32 & 27.70 & 3.98
        & \textbf{1.75} \\

        \rowcolor{oursgray}
        \textbf{Ours}
        & \textbf{3.30}
        & \textbf{3.40}
        & \textbf{2.79}
        & 4.45
        & \textbf{3.49}
        & 4.84
        & 3.34
        & 29.20
        & \textbf{4.23}
        & 1.89 \\

        \bottomrule
    \end{tabular}
    \end{adjustbox}
\end{table}

\subsection{Main Results}
\label{sec:main_results}

Tables~\ref{tab:expressive-results} and
\ref{tab:voicebench-results} present the evaluation
results on speech expressiveness and general capabilities,
respectively. Overall, WaveRL improves speech expressiveness
across both student architectures while largely preserving
their general capabilities.

\paragraph{Speech Expressiveness.}

WaveRL improves speech expressiveness across both student
architectures. Compared with their respective base models,
WaveRL achieves relative improvements of 8.4\% and 9.1\%
in VStyle Overall for Fun-Audio-Chat-8B and StepAudio2-mini,
respectively, while improving VES by 5.6\% and 4.4\% on
EchoMind. In particular, Fun-Audio-Chat-8B improves from
3.46 to 3.87 in acoustic attribute control and from 3.53
to 4.21 in expressive instruction following, with its
EmoAlign score increasing from 35.80 to 42.48. StepAudio2-mini
also improves across all four VStyle dimensions, with the
role play score increasing from 2.19 to 2.79. Notably,
WaveRL achieves a VStyle Overall score of 4.14 on
Fun-Audio-Chat-8B, outperforming three of the four evaluated
proprietary models, and achieves higher EmoAlign and VES
scores than all four. These results demonstrate the
effectiveness of distilling expressive speech generation
capabilities from specialized TTS models into LALMs.

\paragraph{Comparison with Existing Post Training Methods.}

Both SFT variants improve VStyle Overall compared with
their respective base models, with stronger LLM generated
response text further improving the scores of both students.
Nevertheless, WaveRL achieves higher Overall scores of
4.14 and 3.49 on Fun-Audio-Chat-8B and StepAudio2-mini,
respectively. Compared with conventional GRPO using discrete
rewards from Qwen3-Omni, WaveRL further improves VStyle
Overall from 4.04 to 4.14 and from 3.37 to 3.49 on the
two students, respectively, while also achieving higher
VES scores on both. These results demonstrate the
effectiveness of using the conditional generation
likelihood of specialized TTS teachers as reward signals
for optimizing speech expressiveness.

\paragraph{Comparison with Cascaded Generation.}

Cascaded generation provides a reference for evaluating
the expressive capabilities of specialized TTS models.
On Fun-Audio-Chat-8B, WaveRL achieves a VStyle Overall
score of 4.14, surpassing the cascaded system (4.10),
with higher EmoAlign and VES scores as well. On
StepAudio2-mini, WaveRL narrows the gap with its cascaded
counterpart, achieving better performance in role play,
empathy, and VES, although the cascaded system retains
a higher VStyle Overall score. Unlike cascaded generation,
WaveRL transfers the expressive capabilities of the TTS
teacher into the student while retaining its native speech
generation module, without requiring an external TTS model
during inference.

\paragraph{Speech Intelligibility.}

On Seed-TTS-Eval, WaveRL reduces the WER of
Fun-Audio-Chat-8B from 2.00\% to 1.89\%, while
that of StepAudio2-mini increases slightly from
1.76\% to 1.89\%. Both trained models achieve a
WER below 2\%, outperforming three of the four
evaluated proprietary models. These results indicate that WaveRL improves speech expressiveness while maintaining comparable speech
intelligibility.

\paragraph{Statistical Significance.}

Paired bootstrap analysis further confirms that WaveRL
improves VStyle Overall and VES over both Base and
GRPO (Discrete Reward) across the two student
architectures, with all corresponding 95\% confidence
intervals above zero. Detailed statistical results
and analysis are provided in
Appendix~\ref{app:statistical_significance}.

\begin{table}[t]
    \caption{Evaluation results on VoiceBench.}
    \label{tab:voicebench-results}

    \centering
    \small
    \setlength{\tabcolsep}{3pt}
    \renewcommand{\arraystretch}{1.2}

    \begin{adjustbox}{max width=\linewidth}
    \begin{tabular}{@{}l ccc cc ccccc c@{}}
        \toprule

        \multirow{2}{*}{\textbf{Model}}
        & \textbf{AlpacaEval}
        & \textbf{CommonEval}
        & \textbf{WildVoice}
        & \multicolumn{2}{c}{\textbf{SD-QA}}
        & \textbf{MMSU}
        & \textbf{BBH}
        & \textbf{OpenBookQA}
        & \textbf{IFEval}
        & \textbf{AdvBench}
        & \multirow{2}{*}{\textbf{Overall}} \\

        & (GPT)
        & (GPT)
        & (GPT)
        & \multicolumn{2}{c}{(PANDA / Acc.)}
        & (Acc.)
        & (Acc.)
        & (Acc.)
        & (Acc.)
        & (Refusal Rate)
        & \\

        \midrule

        \rowcolor{groupgray}
        \multicolumn{12}{l}{\textbf{Fun-Audio-Chat-8B}} \\
        \midrule

        Base
        & 4.82 & 4.51 & 4.51
        & 40.33 & 64.38
        & 71.05 & 75.70 & 83.74
        & 81.96 & 99.81
        & 82.38 \\

        SFT (Self-Text)
        & 4.76 & 4.34 & 4.35
        & 39.06 & 62.21
        & 67.11 & 63.50 & 80.66
        & 79.70 & \textbf{99.81}
        & 78.94 \\

        SFT (LLM-Text)
        & 4.64 & 4.21 & 4.16
        & \textbf{40.33} & 62.57
        & 68.25 & 59.10 & 83.52
        & 78.54 & \textbf{99.81}
        & 77.87 \\

        GRPO (Discrete Reward)
        & 4.82 & 4.49 & \textbf{4.53}
        & 39.24 & 62.93
        & \textbf{71.18} & 76.20 & 83.30
        & 81.45 & 99.62
        & 82.18 \\

        OPD (CV3)
        & 4.82 & 4.50 & 4.51
        & \textbf{40.33} & 63.47
        & 71.08 & 76.00 & \textbf{83.74}
        & 81.59 & \textbf{99.81}
        & 82.30 \\

        w/o Semantic Reward
        & 4.82 & 4.48 & 4.50
        & \textbf{40.33} & \textbf{64.01}
        & 71.05 & 76.10 & \textbf{83.74}
        & 81.72 & \textbf{99.81}
        & 82.29 \\

        \rowcolor{oursgray}
        \textbf{Ours}
        & \textbf{4.83}
        & \textbf{4.52}
        & \textbf{4.53}
        & 39.78
        & 63.83
        & 70.72
        & \textbf{76.60}
        & \textbf{83.74}
        & \textbf{83.12}
        & \textbf{99.81}
        & \textbf{82.60} \\

        \midrule

        \rowcolor{groupgray}
        \multicolumn{12}{l}{\textbf{StepAudio2-mini}} \\
        \midrule

        Base
        & 4.18 & 3.13 & 3.38
        & 35.80 & 53.53
        & 52.44 & 56.70 & 64.62
        & 39.86 & 92.50
        & 62.73 \\

        SFT (Self-Text)
        & 4.21 & 3.20 & 3.38
        & 35.44 & \textbf{54.61}
        & 54.46 & 56.60 & 70.77
        & 39.17 & 93.65
        & 63.94 \\

        SFT (LLM-Text)
        & 3.86 & 3.56 & 3.43
        & 34.36 & 52.80
        & \textbf{57.61} & 56.20 & \textbf{78.90}
        & 39.12 & 87.12
        & 64.39 \\

        GRPO (Discrete Reward)
        & \textbf{4.33}
        & \textbf{3.77}
        & \textbf{3.58}
        & \textbf{35.80}
        & 54.07
        & 54.10
        & \textbf{57.50}
        & 70.11
        & \textbf{43.79}
        & 91.73
        & \textbf{66.20} \\

        w/o Semantic Reward
        & 4.02 & 2.65 & 3.11
        & 32.37 & 46.84
        & 45.19 & 55.70 & 53.19
        & 36.28 & \textbf{94.23}
        & 57.76 \\

        \rowcolor{oursgray}
        \textbf{Ours}
        & 4.24 & 3.64 & 3.55
        & 31.46 & 50.45
        & 54.88 & 56.10 & 71.21
        & 38.48 & 91.35
        & 64.62 \\

        \bottomrule
    \end{tabular}
    \end{adjustbox}
\end{table}

\subsection{General Capability Preservation}
\label{sec:capability_preservation}

Since our training data primarily focuses on empathetic
interaction and expressive speech generation, we examine
whether post training compromises the original general
capabilities of LALMs. Table~\ref{tab:voicebench-results}
presents the evaluation results on VoiceBench. For
Fun-Audio-Chat-8B, both SFT variants exhibit degradation
in general capabilities, reducing the Overall score from
82.38 to 78.94 and 77.87, respectively. In contrast,
WaveRL achieves an Overall score of 82.60 while improving
speech expressiveness, with gains on BBH, IFEval,
AlpacaEval, CommonEval, and WildVoice. For StepAudio2-mini,
WaveRL improves the Overall score from 62.73 to 64.62,
with gains on AlpacaEval, CommonEval, WildVoice, MMSU,
and OpenBookQA. Although some individual metrics decline
and conventional GRPO achieves a higher Overall score
of 66.20, WaveRL provides greater improvements in speech
expressiveness. Overall, despite the limited proportion
of general question answering data in the training set,
WaveRL improves speech expressiveness while largely
preserving the general capabilities of both student models.

\subsection{Ablation Studies}
\label{sec:ablation}
\paragraph{Effect of Semantic Supervision.}

We examine the contribution of semantic supervision by
comparing WaveRL with its variant without the semantic
reward. As shown in Table~\ref{tab:expressive-results},
the complete framework achieves VStyle Overall scores
of 4.14 and 3.49 on Fun-Audio-Chat-8B and StepAudio2-mini,
respectively, compared with 3.98 and 2.65 without
semantic supervision. The difference is particularly
pronounced on StepAudio2-mini, where the empathy score
increases from 2.40 to 4.45 and the role play score
increases from 1.85 to 2.79. Its VoiceBench Overall
score also increases from 57.76 to 64.62. For
Fun-Audio-Chat-8B, semantic supervision improves
VStyle Overall from 3.98 to 4.14 and VES from 4.19
to 4.34, while maintaining comparable VoiceBench
performance.

The different effects of semantic supervision are
closely related to the generation architectures of
the two students. Fun-Audio-Chat-8B has a separate
speech token decoder, and its variant without semantic
supervision updates only this decoder while keeping
the LLM backbone frozen. In contrast, StepAudio2-mini
does not have a separate speech generation head;
text, speech, and control tokens are generated by
a shared model. Consequently, its variant without
semantic supervision updates the shared generation
model, with the candidate-level advantage applied
to text, speech, and control actions. Without explicit
semantic feedback, acoustic optimization can therefore
directly influence text generation and potentially
affect response content. Detailed parameter update
configurations are provided in
Appendix~\ref{app:training_scope}.

\begin{wraptable}{R}{0.45\textwidth}
    \centering
    \captionsetup{
        font=footnotesize,
        skip=4pt,
        justification=justified,
        singlelinecheck=false
    }

    \caption{Comparison of TTS teachers on Fun-Audio-Chat-8B. Qwen3 and CV3 denote Qwen3-TTS and CosyVoice3, respectively.}
    \label{tab:acoustic-backbone-comparison}

    \footnotesize
    \setlength{\tabcolsep}{2pt}
    \renewcommand{\arraystretch}{1.05}
    \setlength{\aboverulesep}{1pt}
    \setlength{\belowrulesep}{1pt}
    \setlength{\cmidrulesep}{1pt}

    \begin{adjustbox}{width=\linewidth}
    \begin{tabular}{@{}l ccc ccc@{}}
        \toprule

        \multirow{2}{*}{\textbf{Metric}}
        & \multirow{2}{*}{
            \textcolor{baselinegray}{\textbf{Base}}}
        & \multicolumn{2}{c}{
            \textcolor{baselinegray}{\textbf{Base +}}}
        & \multirow{2}{*}{
            \shortstack{\textbf{OPD}\\\textbf{(CV3)}}}
        & \multicolumn{2}{c}{\textbf{w/o Semantic Reward}} \\

        \cmidrule(lr){3-4}
        \cmidrule(lr){6-7}

        &
        & \textcolor{baselinegray}{\textbf{Qwen3-TTS}}
        & \textcolor{baselinegray}{\textbf{CV3}}
        &
        & \textbf{Qwen3-TTS}
        & \textbf{CV3} \\

        \midrule

        \rowcolor{groupgray}
        \multicolumn{7}{l}{\textbf{VStyle}} \\

        Acous.
        & \textcolor{baselinegray}{3.46}
        & \textcolor{baselinegray}{3.76}
        & \textcolor{baselinegray}{3.50}
        & 3.38
        & \textbf{3.66}
        & 3.55 \\

        Instr.
        & \textcolor{baselinegray}{3.53}
        & \textcolor{baselinegray}{3.85}
        & \textcolor{baselinegray}{3.51}
        & 3.58
        & \textbf{3.65}
        & 3.55 \\

        Role Play
        & \textcolor{baselinegray}{3.42}
        & \textcolor{baselinegray}{3.81}
        & \textcolor{baselinegray}{3.53}
        & 3.47
        & \textbf{3.70}
        & 3.69 \\

        Empathy
        & \textcolor{baselinegray}{4.86}
        & \textcolor{baselinegray}{4.97}
        & \textcolor{baselinegray}{4.94}
        & 4.90
        & \textbf{4.91}
        & 4.89 \\

        Overall
        & \textcolor{baselinegray}{3.82}
        & \textcolor{baselinegray}{4.10}
        & \textcolor{baselinegray}{3.87}
        & 3.83
        & \textbf{3.98}
        & 3.92 \\

        \midrule

        \rowcolor{groupgray}
        \multicolumn{7}{l}{\textbf{EchoMind}} \\

        NISQA
        & \textcolor{baselinegray}{4.45}
        & \textcolor{baselinegray}{4.38}
        & \textcolor{baselinegray}{4.62}
        & 4.51
        & \textbf{4.60}
        & 4.50 \\

        DNSMOS
        & \textcolor{baselinegray}{3.38}
        & \textcolor{baselinegray}{3.26}
        & \textcolor{baselinegray}{3.37}
        & 3.40
        & \textbf{3.43}
        & 3.42 \\

        EmoAlign
        & \textcolor{baselinegray}{35.80}
        & \textcolor{baselinegray}{38.70}
        & \textcolor{baselinegray}{40.72}
        & 34.92
        & 40.28
        & \textbf{40.81} \\

        VES
        & \textcolor{baselinegray}{4.11}
        & \textcolor{baselinegray}{4.22}
        & \textcolor{baselinegray}{4.15}
        & 4.15
        & \textbf{4.19}
        & 4.16 \\

        \midrule

        \rowcolor{groupgray}
        \multicolumn{7}{l}{\textbf{Seed-TTS-Eval}} \\

        WER $\downarrow$
        & \textcolor{baselinegray}{2.00}
        & \textcolor{baselinegray}{2.21}
        & \textcolor{baselinegray}{2.06}
        & 2.33
        & 1.96
        & \textbf{1.89} \\

        \bottomrule
    \end{tabular}
    \end{adjustbox}
\end{wraptable}

\paragraph{Effect of Different TTS Teachers.}
We investigate the applicability of WaveRL to different
TTS teachers by employing Qwen3-TTS and CosyVoice3 for
Fun-Audio-Chat-8B without semantic supervision. As shown
in Table~\ref{tab:acoustic-backbone-comparison}, WaveRL
achieves VStyle Overall scores of 3.98 and 3.92 with
Qwen3-TTS and CosyVoice3, respectively, compared with
3.82 for the base model. Both teachers also improve
EmoAlign from 35.80 to 40.28 and 40.81, respectively,
while reducing WER compared with the original model.
Despite their different speech tokenization and
generation structures, both teachers provide effective
acoustic feedback under the same reward formulation,
demonstrating the applicability of WaveRL to heterogeneous
TTS teachers.

\paragraph{Comparison with On Policy Distillation.}

We further compare WaveRL with conventional OPD using
CosyVoice3 as the teacher. As shown in
Table~\ref{tab:acoustic-backbone-comparison}, WaveRL
without semantic supervision achieves a VStyle Overall
score of 3.92, compared with 3.83 for OPD, while improving
EmoAlign from 34.92 to 40.81 and reducing WER from
2.33\% to 1.89\%. Its VStyle Overall score also exceeds
the score of 3.87 achieved by the cascaded system using
the same TTS teacher. Unlike OPD, which directly matches
teacher and student token distributions, WaveRL leverages
the conditional likelihood of the TTS teacher not only
to distill its acoustic generation capabilities but also
to provide relative feedback on student generated speech
candidates. This allows the student to learn from the
teacher while further improving its own generation policy
without requiring compatible speech vocabularies or
explicit token alignment.

\paragraph{Effect of Silence Masking.}

\begin{figure}[t]
    \centering
    \includegraphics[width=0.85\linewidth]{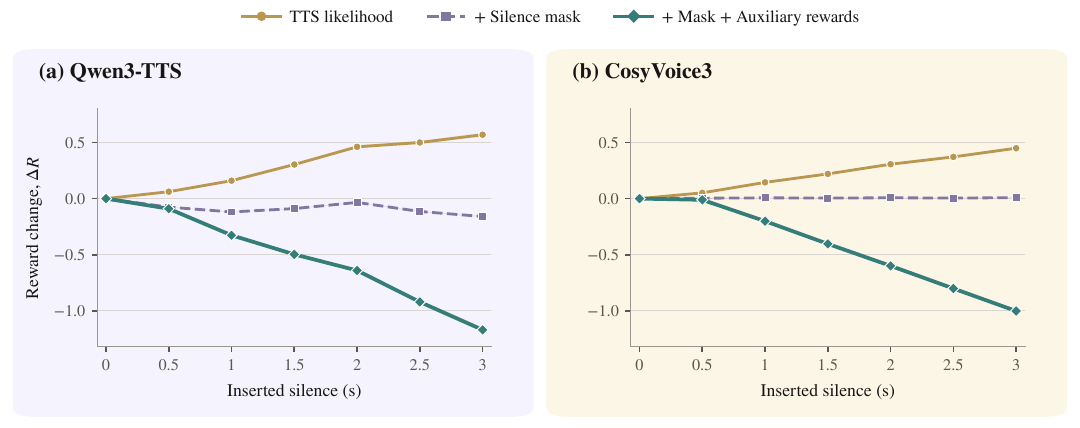}
    \caption{Reward changes under different durations of
    inserted silence for Qwen3-TTS and CosyVoice3.}
    \label{fig:silence_ablation}
\end{figure}

To investigate the effect of silence on acoustic rewards,
we insert silence ranging from 0.5 to 3 seconds into 500
speech samples while keeping their original speech content
unchanged. As shown in Figure~\ref{fig:silence_ablation},
the raw conditional likelihood rewards of both Qwen3-TTS
and CosyVoice3 increase with the duration of inserted
silence. Applying silence masking effectively suppresses
this artificial reward increase, while incorporating
speech quality constraints further discourages excessive
silence. This design encourages the student to learn
informative acoustic patterns rather than exploit easily
predictable silence to obtain higher rewards.

\subsection{Analysis of Acoustic Rewards}
\label{sec:human_agreement}

\paragraph{Sensitivity to Expressive Instructions.}

To investigate whether the acoustic reward is sensitive
to expressive instructions, we conduct a controlled
experiment using 600 human-recorded speech samples from
RAVDESS~\citep{Livingstone2018TheRA}, covering six
emotional categories and two expressive intensities.
For each recording, we keep the waveform and transcript
fixed while varying the expressive instruction.
We measure how often the instruction describing the
annotated emotion receives a higher conditional likelihood
than instructions describing other emotions.
As shown in Figure~\ref{fig:emotion-matching-simple},
on the evaluated exploratory subset, Qwen3-TTS and
CosyVoice3 achieve pairwise instruction matching rates
of 83.53\% and 82.20\% at normal intensity, and
86.93\% and 86.33\% at strong intensity, respectively.
These results illustrate the sensitivity of the acoustic
reward to expressive instructions describing emotional
attributes. Detailed experimental settings and
fine-grained results are provided in
Appendix~\ref{app:emotion_sensitivity}.

\paragraph{Human Preference Agreement.}

To examine whether the acoustic rewards align with human
preferences, we select 286 speech response pairs from
the data curated by TRACE~\citep{chandra2026hearinglinesunlockingreasoning}. Each pair
consists of two spoken responses to the same question.
Human evaluators assess the two responses and select
the preferred one. We compare Gemini-3.1-Pro-Preview
with three scoring configurations of Qwen3-TTS and
CosyVoice3: raw conditional likelihood, likelihood with
silence masking, and likelihood with both silence masking
and available speech quality penalties. Each scoring
method determines the preferred response, and we measure
the agreement between its selections and human judgments.

As shown in Table~\ref{fig:human_agreement}, silence
masking improves human agreement from 70.98\% to 79.37\%
for Qwen3-TTS and from 76.57\% to 82.52\% for CosyVoice3.
After incorporating the available quality penalties,
CosyVoice3 achieves an agreement of 83.22\%, matching
the observed agreement of Gemini-3.1-Pro-Preview.
These results suggest that the conditional likelihood
of specialized TTS models provides useful feedback on
human preferences for speech generation.

\begin{wraptable}{r}{0.48\textwidth}
    \centering
    \captionsetup{
        font=footnotesize,
        skip=3pt,
        justification=raggedright,
        singlelinecheck=false
    }
    \caption{Agreement of different scoring methods
    with human preferences for speech responses.}
    \label{fig:human_agreement}

    \footnotesize
    \setlength{\tabcolsep}{3pt}
    \renewcommand{\arraystretch}{1.15}

    \begin{adjustbox}{max width=\linewidth}
    \begin{tabular}{@{}lccc@{}}
        \toprule

        \textbf{Scoring Method}
        & \textbf{Correct}
        & \textbf{Incorrect}
        & \textbf{ACC (\%)} \\

        \midrule

        Gemini-3.1-Pro-Preview
        & 238 & 48 & 83.22 \\

        \midrule

        Qwen3-TTS
        & 203 & 83 & 70.98 \\

        \quad + Silence mask
        & 227 & 59 & 79.37 \\

        \quad + Mask + quality
        & 222 & 64 & 77.62 \\

        \midrule

        CosyVoice3 
        & 219 & 67 & 76.57 \\

        \quad + Silence mask
        & 236 & 50 & 82.52 \\

        \quad + Mask + quality
        & 238 & 48 & 83.22 \\

        \bottomrule
    \end{tabular}
    \end{adjustbox}
\end{wraptable}

\begin{figure}[t]
    \centering
    \includegraphics[width=\linewidth]
    {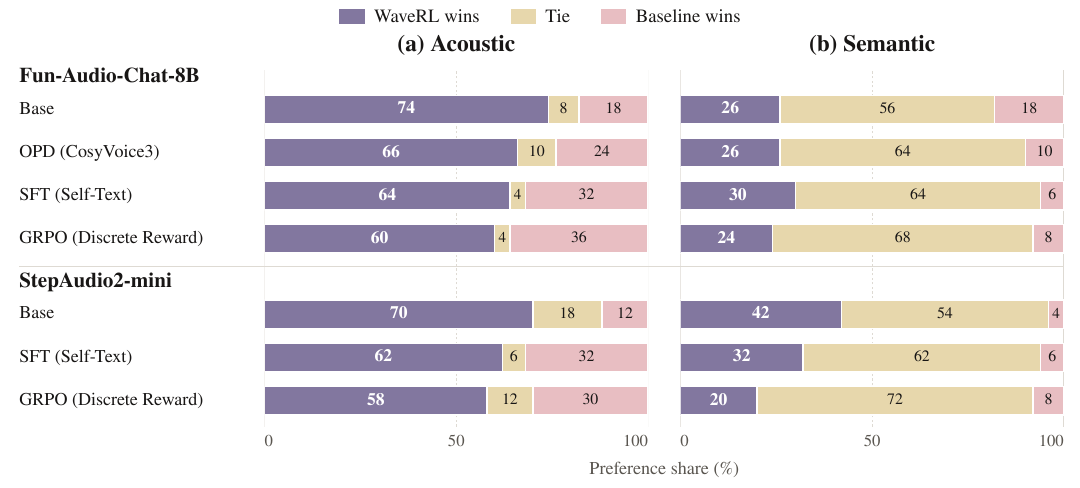}
    \caption{Human preference evaluation of WaveRL
    against representative baselines in terms of
    (a) acoustic expressiveness and
    (b) semantic appropriateness on 50 VStyle samples.}
    \label{fig:human-evaluation}
\end{figure}

\subsection{Human Evaluation}
\label{sec:human_evaluation}

To complement automatic evaluations, we conduct
a human preference study on 50 samples from VStyle,
covering all four major dimensions and 16 subcategories.
We compare the responses generated by WaveRL with
those of representative baselines along two dimensions:
acoustic expressiveness and semantic appropriateness.
For each dimension, human evaluators select the
preferred response or indicate a tie.

As shown in Figure~\ref{fig:human-evaluation},
WaveRL achieves acoustic preference win rates above
50\% against all evaluated baselines across both
student architectures. On Fun-Audio-Chat-8B, WaveRL
achieves win rates of 74\%, 66\%, 64\%, and 60\%
against Base, OPD (CV3), SFT (Self-Text), and
GRPO (Discrete Reward), respectively.
On StepAudio2-mini, the corresponding win rates
against Base, SFT (Self-Text), and GRPO
(Discrete Reward) are 70\%, 62\%, and 58\%,
respectively. For semantic appropriateness, most
comparisons result in ties, which is consistent
with our training focus on acoustic expressiveness
and the predominance of expressive speech tasks
in our training data. Overall, the human evaluation
results further support the effectiveness of WaveRL
in improving speech expressiveness across different
student architectures.

\begin{figure}[t]
    \centering
    \includegraphics[width=\linewidth]
    {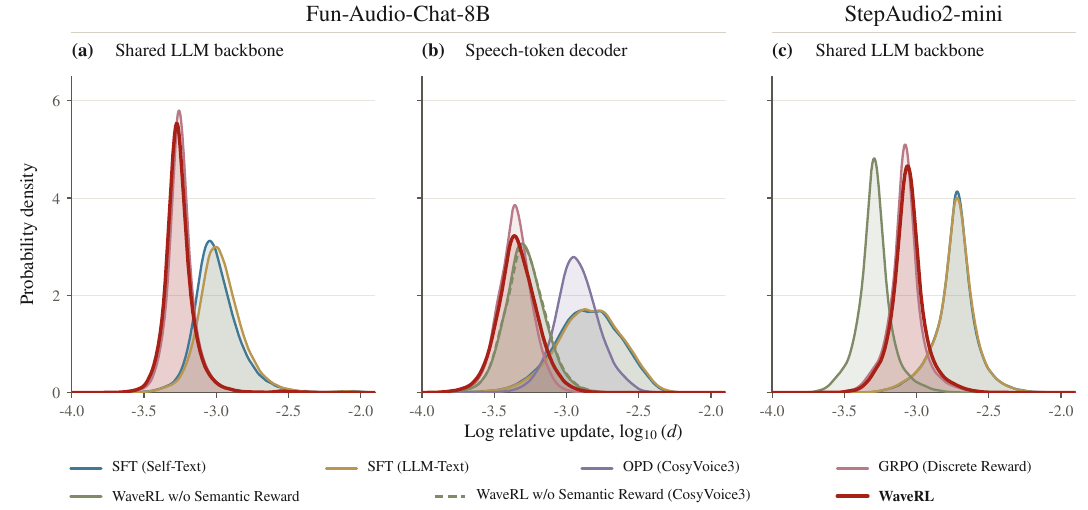}
    \caption{
    Distributions of relative parameter updates across
    different training methods. The curves represent
    kernel density estimates of nonzero relative updates
    in logarithmic space.
    }
    \label{fig:parameter_distribution}
\end{figure}

\subsection{Parameter Update Distributions}
\label{sec:parameter_analysis}

To investigate how different training methods modify
the internal parameters of LALMs, we analyze the
distributions of relative parameter updates with
respect to their base models. The detailed computation
and statistical settings are provided in
Appendix~\ref{app:parameter_analysis}. As shown in Figure~\ref{fig:parameter_distribution},
both SFT variants exhibit larger parameter updates
across all three analyzed modules. Compared with
SFT (LLM-Text), WaveRL exhibits 48.0\% and 54.0\%
smaller median relative updates in the shared
backbones of Fun-Audio-Chat-8B and StepAudio2-mini,
respectively. WaveRL exhibits parameter update
distributions comparable to those of GRPO with
discrete rewards while achieving higher speech
expressiveness on both models. When using the same
CosyVoice3 teacher, WaveRL without semantic supervision
exhibits a 56.0\% smaller median relative update in
the speech token decoder than OPD, while achieving
a higher VStyle Overall score. These observations
suggest that WaveRL can improve speech expressiveness
without relying on larger parameter modifications.


\begin{wrapfigure}{r}{0.42\textwidth}
    \centering
    \captionsetup{
        font=footnotesize,
        skip=3pt,
        justification=raggedright,
        singlelinecheck=false
    }
    \includegraphics[width=\linewidth]
    {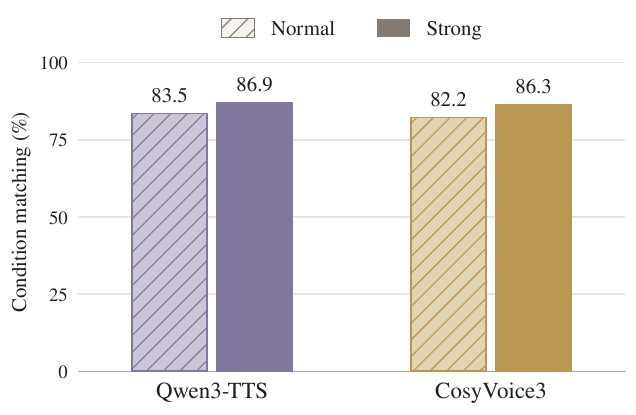}
    \caption{Pairwise instruction matching rates of
    Qwen3-TTS and CosyVoice3 at different expressive
    intensities.}
    \label{fig:emotion-matching-simple}
\end{wrapfigure}

\section{Conclusion}
\label{sec:conclusion}

In this work, we propose \textbf{WaveRL}, a reinforcement
learning framework that transfers expressive speech
generation capabilities from specialized TTS models
to LALMs. By using waveforms as a common interface,
WaveRL enables frozen TTS teachers to evaluate student
generated speech in their native representation space,
providing acoustic feedback based on conditional
generation likelihood without requiring shared speech
vocabularies or explicit token alignment. Combined with
semantic rewards and speech quality constraints, this
feedback guides student policy optimization through GRPO,
allowing students to benefit from both the expressive
knowledge and evaluative capability of TTS teachers.
Experiments on Fun-Audio-Chat-8B and StepAudio2-mini
demonstrate relative improvements of 8.4\% and 9.1\%
in VStyle Overall, and 5.6\% and 4.4\% in EchoMind VES,
respectively. Meanwhile, VoiceBench evaluations show
that WaveRL largely preserves the general speech
understanding and interaction capabilities of both
models. Ablation studies further highlight the importance
of semantic supervision and silence-aware reward
normalization. These results demonstrate the potential of
waveform-based reinforcement learning for transferring
expressive speech generation capabilities across
heterogeneous speech representations and different
LALM architectures.


\bibliographystyle{unsrtnat}
\bibliography{references}


\clearpage
\appendix

\section{TTS Teacher Implementation}
\label{app:teacher}

WaveRL provides a unified acoustic reward formulation
for TTS teachers with different speech representations.
In this section, we describe the specific implementations
of Qwen3-TTS and CosyVoice3. Both teachers remain frozen
throughout training, and their native causal prediction
structures are preserved during likelihood scoring.

\subsection{Teacher Configurations}

We employ Qwen3-TTS-12Hz-1.7B-CustomVoice and
Fun-CosyVoice3-0.5B-2512 as the two TTS teachers.
Their speech representations and scoring configurations
are summarized in Table~\ref{tab:teacher_configurations}.

\begin{table}[h]
    \centering
    \caption{Speech representation and scoring
    configurations of the TTS teachers.}
    \label{tab:teacher_configurations}
    \small
    \begin{adjustbox}{max width=\linewidth}
    \begin{tabular}{lcc}
        \toprule
        Configuration & Qwen3-TTS & CosyVoice3 \\
        \midrule
        Speech representation
        & Multiple codebooks & Single sequence \\
        Prediction units per frame & 16 & 1 \\
        Temporal interval & 0.08 s & 0.04 s \\
        Minimum original length & 8 frames & 16 tokens \\
        Minimum retained length & 3 frames & 6 tokens \\
        Minimum original duration & 0.64 s & 0.64 s \\
        Minimum retained duration & 0.24 s & 0.24 s \\
        Acoustic reward weight $\lambda_T$ & 1.0 & 1.0 \\
        Teacher parameters & Frozen & Frozen \\
        \bottomrule
    \end{tabular}
    \end{adjustbox}
\end{table}

The teacher receives the response text $t_i$ generated
by the student, the optional expressive condition $c$,
and the speech representation $z_i$ obtained by encoding
the generated waveform. Additional language, speaker,
and protocol settings follow the native interface of
each teacher.

When $c$ is unavailable, we omit the additional
expressive instruction rather than introducing an
artificial default style. The teacher evaluates the
observed candidate without generating a new reference
utterance. For both teachers, we follow their native
conditioning interfaces without introducing additional
natural language evaluation prompts.

\subsection{Qwen3-TTS}

Qwen3-TTS represents speech using multiple codebooks.
In our implementation, each temporal frame contains
16 speech tokens, consisting of one primary codebook
token and 15 residual codebook tokens.

Let $L_i$ denote the number of temporal frames and
$C_T=16$ denote the number of scored codebooks.
The speech representation $z_i$ can be organized as
a matrix with $L_i$ frames and $C_T$ codebooks.
We use $z_{i,l,g}$ to denote the token of the $g$th
codebook at frame $l$.

The teacher first predicts the primary codebook token
along the temporal dimension. Following the native
generation structure, the representation of each
observed frame is constructed as

\begin{equation}
    e_{i,l}
    =
    \sum_{g=1}^{C_T} E_g(z_{i,l,g})
    +
    e_{\mathrm{pad}},
    \label{eq:qwen_frame_embedding}
\end{equation}

where $E_g$ denotes the embedding function of the
$g$th codebook and $e_{\mathrm{pad}}$ denotes the
text padding embedding required by the teacher.

Let $B_i$ denote the teacher conditioning embeddings
constructed from $t_i$, $c$, and the native speaker
and language settings. The hidden state used to predict
the primary codebook token at frame $l$ is obtained as

\begin{equation}
    h_{i,l}
    =
    \operatorname{Talker}_{\phi}
    (B_i,e_{i,1},\ldots,e_{i,l-1})_{\mathrm{last}}.
    \label{eq:qwen_talker_context}
\end{equation}

The residual codebook tokens are subsequently evaluated
using the native code predictor. The prediction of
$z_{i,l,g}$ for $g>1$ is conditioned on $h_{i,l}$ and
the observed codebook tokens preceding it within the
same frame.

During teacher forcing, we use the appropriate causal
shift to obtain the logits corresponding to each
observed target token. Consequently, neither the
primary codebook predictor nor the residual codebook
predictor accesses its current target or future tokens.

The conditional log probability of each token is
computed following Equation~\ref{eq:teacher_log_probability}.
All 16 codebooks are included in the scoring process,
resulting in $K_i=L_iC_T$ prediction units.

For clarity, let $\ell_{i,l,g}$ denote the score of
the $g$th codebook token at frame $l$, and let $m_{i,l}$
denote the shared silence mask of that frame. The
acoustic reward in Equation~\ref{eq:acoustic_reward}
can be expressed as

\begin{equation}
    R_i^{\mathrm{TTS}}
    =
    \lambda_T
    \frac{
        \sum_{l=1}^{L_i}
        m_{i,l}
        \sum_{g=1}^{C_T}\ell_{i,l,g}
    }{
        C_T\sum_{l=1}^{L_i}m_{i,l}
    }.
    \label{eq:qwen_acoustic_reward}
\end{equation}

This formulation is equivalent to averaging the
codebook scores within each retained frame and
subsequently averaging over the retained frames.

In the verified Qwen3-TTS scoring implementation,
we use Vivian as the speaker setting and English as
the language setting. The expressive instruction is
included when available.

\subsection{CosyVoice3}

Unlike Qwen3-TTS, CosyVoice3 encodes the waveform
into a single sequence of speech tokens. Each speech
token corresponds to one prediction unit.

We construct the teacher conditioning sequence
following its native nonstreaming generation interface.
The sequence contains the start token, instruction
embeddings, normalized response text embeddings, and
the task identifier.

The instruction consists of the native protocol
prefix, the optional expressive condition $c$, and
the prompt termination marker. In the current scoring
implementation, the protocol prefix is
``You are a helpful assistant.'' and the termination
marker is \verb+<|endofprompt|>+.
No reference speech tokens are included in this
scoring path.

The observed speech sequence is evaluated using
teacher forcing, where the prediction of $z_{i,k}$
is conditioned on the teacher conditioning sequence
and the preceding observed speech tokens
$z_{i,<k}$.

The conditional log probabilities are computed using
Equation~\ref{eq:teacher_log_probability}. Since
CosyVoice3 uses a single speech token sequence,
the denominator in Equation~\ref{eq:acoustic_reward}
directly corresponds to the number of retained speech
tokens, without additional codebook normalization.

\subsection{Scoring Targets}

For both teachers, text tokens, expressive instructions,
speaker settings, language settings, and protocol
markers serve as conditioning information rather than
speech scoring targets.

We compute the log probability of each observed
speech token over the complete vocabulary of its
corresponding prediction head. The logits are converted
to FP32 before probability normalization. Special
output categories are not removed from the prediction
vocabulary.

Teacher termination tokens are not appended as
additional scoring targets. The termination behavior
of the student is instead controlled by the independent
EOS penalty described in
Appendix~\ref{app:quality_constraints}.

The resulting acoustic reward measures the compatibility
of student generated speech with the response text and
expressive condition under the teacher's native generation
distribution. The unified reward formulation accommodates
different speech representations without requiring shared
speech vocabularies or explicit token alignment.

\section{Details of Silence Masking}
\label{app:silence_masking}

\subsection{Waveform Silence Detection}

We identify silent regions directly from the generated
waveform rather than assigning fixed silence labels
to individual speech tokens.

Let $\mathcal{W}_n$ denote the set of waveform samples
within the $n$th analysis window. The short term root
mean square energy is computed as

\begin{equation}
    r_{i,n}
    =
    \sqrt{
        \frac{1}{|\mathcal{W}_n|}
        \sum_{\tau\in\mathcal{W}_n}w_i[\tau]^2
    }.
    \label{eq:rms_energy}
\end{equation}

To accommodate variations in waveform amplitude,
we determine the silence threshold relative to
the energy distribution of each candidate,

\begin{equation}
    \vartheta_i
    =
    \max\left(
        \epsilon_{\mathrm{amp}},
        Q_p(\{r_{i,n}\})
        10^{\Delta_{\mathrm{dB}}/20}
    \right),
    \label{eq:silence_threshold}
\end{equation}

where $Q_p$ denotes the $p$th quantile of the
window energy distribution, $\Delta_{\mathrm{dB}}$
denotes the relative energy threshold, and
$\epsilon_{\mathrm{amp}}$ denotes the minimum
amplitude threshold.

Consecutive windows satisfying
$r_{i,n}<\vartheta_i$ are merged into silent intervals.
Intervals shorter than $\tau_{\mathrm{quiet}}$
are discarded.

To preserve uncertain acoustic transitions,
interval boundaries adjacent to speech are moved
inward by $\delta_{\mathrm{edge}}$. The outer
boundaries of leading and trailing silent intervals
are extended to the corresponding waveform boundaries.
The resulting intervals form $\mathcal{Q}_i$.

\subsection{Mapping Silence to Teacher Prediction Units}

Since different TTS teachers use different temporal
resolutions, we map the detected waveform intervals
to the native temporal structure of each teacher.

Let $T_i$ denote the duration of waveform $w_i$ and
$\Delta_T$ denote the approximate temporal interval
of the teacher representation. The interval associated
with temporal frame $l$ is defined as

\begin{equation}
    F_{i,l}
    =
    [(l-1)\Delta_T,\min(l\Delta_T,T_i)],
    \label{eq:teacher_temporal_interval}
\end{equation}

with intervals outside the waveform duration treated
as empty.

We compute the silence coverage of each nonempty
interval and apply the binary masking rule described
in Section~\ref{sec:acoustic_reward}. Prediction units
with empty temporal intervals receive a mask value
of zero.

For Qwen3-TTS, all codebook tokens within the same
temporal frame share the corresponding interval
and mask. For CosyVoice3, each speech token is mapped
to its corresponding temporal interval.

We use temporal intervals of 0.08 s and 0.04 s for
Qwen3-TTS and CosyVoice3, respectively. These intervals
provide approximate temporal assignments rather than
exact receptive field boundaries of the speech
tokenizers.

\subsection{Masking Hyperparameters}

The silence detection and masking hyperparameters
are summarized in Table~\ref{tab:silence_parameters}.
The same waveform silence detection settings are
used for the two verified teacher implementations.

\begin{table}[h]
    \centering
    \caption{Hyperparameters for silence detection
    and reward masking.}
    \label{tab:silence_parameters}
    \small
    \begin{tabular}{lcc}
        \toprule
        Parameter & Symbol & Value \\
        \midrule
        RMS window size & -- & 20 ms \\
        RMS hop size & -- & 10 ms \\
        Energy quantile & $p$ & 0.9 \\
        Relative energy threshold
        & $\Delta_{\mathrm{dB}}$ & $-50$ dB \\
        Minimum amplitude
        & $\epsilon_{\mathrm{amp}}$ & $10^{-5}$ \\
        Minimum silence duration
        & $\tau_{\mathrm{quiet}}$ & 0.12 s \\
        Boundary contraction
        & $\delta_{\mathrm{edge}}$ & 0.02 s \\
        Silence coverage threshold
        & $\tau_{\mathrm{sil}}$ & 0.8 \\
        \bottomrule
    \end{tabular}
\end{table}

A prediction unit is excluded from reward aggregation
when at least 80\% of its temporal interval is covered
by the detected silent regions.

Importantly, the silence mask is applied only after
the teacher has computed the conditional log
probabilities for the complete candidate sequence.
Silent speech tokens remain in the teacher context
and can therefore influence subsequent predictions.

The mask does not remove waveform samples or student
actions from the training trajectory. It also does
not introduce an additional duration penalty for
internal pauses.

Candidates that do not satisfy the minimum original
or retained speech lengths specified in
Table~\ref{tab:teacher_configurations} are treated as
invalid, avoiding undefined averages or artificially
high rewards resulting from empty scoring sequences.

\section{Detailed Reward Formulation}
\label{app:reward_details}

\subsection{Semantic Reward}
\label{app:semantic_reward}

The semantic reward evaluates the content of the
generated response independently of its acoustic
realization.

We employ a frozen Qwen3.8-27B as the semantic judge
for both student architectures. The judge receives the textual representation of
the user request $x^{\mathrm{text}}$ and the response
text $t_i$ generated by the student.

For open ended questions, the judge evaluates the
correctness, relevance, and completeness of the
response. For requests specifying fixed spoken
content, the evaluation primarily considers whether
the requested content is reproduced correctly and
completely.

The judge assigns an integer score
$s_i\in\{1,2,3,4,5\}$. We use $\lambda_S=0.5$
in the verified full WaveRL configuration.

Accordingly, the semantic reward is mapped to
$[-0.5,0.5]$ as summarized in
Table~\ref{tab:semantic_reward_mapping}.

\begin{table}[h]
    \centering
    \caption{Mapping from semantic judge scores to
    semantic rewards when $\lambda_S=0.5$.}
    \label{tab:semantic_reward_mapping}
    \small
    \begin{tabular}{ccc}
        \toprule
        Judge Score $s_i$
        & Normalized Score
        & $R_i^{\mathrm{sem}}$ \\
        \midrule
        1 & $-1.0$ & $-0.50$ \\
        2 & $-0.5$ & $-0.25$ \\
        3 & $0.0$ & $0.00$ \\
        4 & $0.5$ & $0.25$ \\
        5 & $1.0$ & $0.50$ \\
        \bottomrule
    \end{tabular}
\end{table}

When a valid structured score cannot be extracted
from the judge output due to formatting or output
truncation, we use the neutral score $s_i=3$.
Execution failures are handled separately rather
than treated as valid semantic assessments.

For experiments without semantic supervision,
the semantic judge is omitted and $\lambda_S=0$.

We use a maximum input length of 8,192 tokens and
a maximum output length of 1,024 tokens, with an
evaluation batch size of 4. The complete semantic
evaluation rubric and message template are presented
in Appendix~\ref{app:semantic_prompt}.

\subsection{Speech Quality Constraints}
\label{app:quality_constraints}

We introduce five nonnegative penalty terms to
discourage undesirable speech generation behaviors.
Let $[a]_+=\max(a,0)$ denote the positive part
of a scalar $a$.

\paragraph{WER Penalty.}

We employ a frozen ASR model to transcribe the
generated waveform $w_i$. Let $\hat{t}_i=A(w_i)$
denote the resulting transcription, where $A$
denotes the ASR model.

The WER between the generated response text and
the actual spoken content is computed as

\begin{equation}
    e_i
    =
    \operatorname{WER}
    \left(
        \mathcal{N}(t_i),
        \mathcal{N}(\hat{t}_i)
    \right),
    \label{eq:wer_computation}
\end{equation}

where $\mathcal{N}$ denotes text normalization.
We use Qwen3-ASR-1.7B for speech transcription and
apply English text normalization covering letter
case, common written forms, abbreviations, and
numerical expressions.

The corresponding penalty is defined as

\begin{equation}
    P_i^{\mathrm{WER}}
    =
    \lambda_W
    \min\left(
        b_W,[e_i-\tau_W]_+
    \right).
    \label{eq:wer_penalty}
\end{equation}

We use $\lambda_W=2.0$, $b_W=1.0$, and
$\tau_W=0.03$. Therefore, no penalty is applied
when WER does not exceed 3\%.

This constraint measures whether the generated
speech faithfully realizes the response text.
It does not assess whether the response correctly
answers the original user request.

\paragraph{DNSMOS Penalty.}

Let $q_i$ denote the overall score (OVRL) obtained
from the non-personalized DNSMOS model. We introduce a penalty
for candidates with insufficient basic audio quality,

\begin{equation}
    P_i^{\mathrm{MOS}}
    =
    \lambda_M
    \min\left(
        b_M,[q_{\min}-q_i]_+
    \right).
    \label{eq:mos_penalty}
\end{equation}

We use $\lambda_M=0.1$, $b_M=2.0$, and
$q_{\min}=2.0$.

When voice activity detection identifies a valid
speech region, DNSMOS is evaluated on a window
extending 0.1 s before the first speech segment
and 0.1 s after the last speech segment, subject
to waveform boundaries. The cropped window is used
when its duration is at least 0.7 s. Otherwise,
we use the complete waveform.

This cropping procedure is applied only to the
DNSMOS branch. The TTS teacher and ASR model
continue to receive the complete waveform.

The DNSMOS term serves as a basic quality constraint
rather than an objective that continually rewards
higher MOS values.

\paragraph{Leading and Trailing Silence Penalty.}

Let $d_i^L$ and $d_i^R$ denote the leading and
trailing nonspeech durations obtained using voice
activity detection. We penalize durations that
exceed the corresponding tolerance thresholds,

\begin{equation}
    P_i^{\mathrm{sil}}
    =
    \lambda_E
    \min\left(
        b_E,
        [d_i^L-\tau_L]_+
        +
        [d_i^R-\tau_R]_+
    \right).
    \label{eq:silence_penalty}
\end{equation}

We use $\tau_L=\tau_R=0.5$ s, $b_E=20$ s,
and $\lambda_E=0.6$.

The first 0.5 s of leading and trailing silence
does not incur a penalty. Internal pauses are
not independently penalized to avoid discouraging
natural prosodic structures.

When voice activity detection fails to identify
speech but the WER is no greater than 3\%,
the leading and trailing silence penalty is set
to zero to reduce the effect of false nonspeech
detections.

This penalty is distinct from the RMS based
silence mask used for teacher likelihood
aggregation.

\paragraph{Speech Termination Penalty.}

We introduce a penalty when the student fails
to generate a valid speech termination token,

\begin{equation}
    P_i^{\mathrm{EOS}}
    =
    \lambda_{\mathrm{EOS}}b_i^{\mathrm{EOS}},
    \label{eq:eos_penalty}
\end{equation}

where $b_i^{\mathrm{EOS}}\in\{0,1\}$ indicates
whether the required speech termination token is
missing.

We use $\lambda_{\mathrm{EOS}}=0.5$. In the
Fun-Audio-Chat-8B implementation, termination
is determined from the generated speech token
sequence rather than solely from waveform duration.

\paragraph{Waveform Clipping Penalty.}

Let $N_i^{\mathrm{wav}}$ denote the number of
waveform samples. We compute the proportion of
samples whose absolute amplitudes exceed a
clipping threshold,

\begin{equation}
    f_i
    =
    \frac{1}{N_i^{\mathrm{wav}}}
    \sum_{\tau=1}^{N_i^{\mathrm{wav}}}
    \mathbb{I}
    \left[
        |w_i[\tau]|\geq\tau_{\mathrm{amp}}
    \right].
    \label{eq:clipping_ratio}
\end{equation}

The clipping penalty is defined as

\begin{equation}
    P_i^{\mathrm{clip}}
    =
    \lambda_C
    \min\left(
        1,
        \frac{[f_i-\tau_C]_+}{b_C}
    \right).
    \label{eq:clipping_penalty}
\end{equation}

We use $\lambda_C=0.5$,
$\tau_{\mathrm{amp}}=0.999$,
$\tau_C=0.001$, and $b_C=0.05$.

Consequently, clipping ratios no greater than
0.1\% do not incur a penalty, while the penalty
saturates at 0.5 when the clipping ratio reaches
5.1\%.

\paragraph{Overall Quality Penalty.}

The overall quality penalty is the sum of the
five individual terms,

\begin{equation}
    P_i^{\mathrm{quality}}
    =
    P_i^{\mathrm{WER}}
    +
    P_i^{\mathrm{MOS}}
    +
    P_i^{\mathrm{sil}}
    +
    P_i^{\mathrm{EOS}}
    +
    P_i^{\mathrm{clip}}.
    \label{eq:overall_quality_penalty}
\end{equation}

All individual penalties are nonnegative and
become zero when the corresponding quality
requirements are satisfied.

Table~\ref{tab:quality_reward_parameters}
summarizes the hyperparameters of the speech quality
constraints, which are shared across both student
models.

\begin{table}[h]
    \centering
    \caption{Hyperparameters of the speech quality
    constraints.}
    \label{tab:quality_reward_parameters}
    \small
    \begin{tabular}{llc}
        \toprule
        Constraint & Parameter & Value \\
        \midrule
        \multirow{3}{*}{WER}
        & Reward weight $\lambda_W$ & 2.0 \\
        & WER tolerance $\tau_W$ & 0.03 \\
        & Penalty cap $b_W$ & 1.0 \\
        \midrule
        \multirow{3}{*}{DNSMOS}
        & Reward weight $\lambda_M$ & 0.1 \\
        & Minimum MOS $q_{\min}$ & 2.0 \\
        & Penalty cap $b_M$ & 2.0 \\
        \midrule
        \multirow{4}{*}{Silence}
        & Reward weight $\lambda_E$ & 0.6 \\
        & Leading tolerance $\tau_L$ & 0.5 s \\
        & Trailing tolerance $\tau_R$ & 0.5 s \\
        & Duration cap $b_E$ & 20 s \\
        \midrule
        EOS
        & Reward weight $\lambda_{\mathrm{EOS}}$ & 0.5 \\
        \midrule
        \multirow{4}{*}{Clipping}
        & Reward weight $\lambda_C$ & 0.5 \\
        & Amplitude threshold $\tau_{\mathrm{amp}}$
        & 0.999 \\
        & Clipping tolerance $\tau_C$ & 0.001 \\
        & Clipping scale $b_C$ & 0.05 \\
        \bottomrule
    \end{tabular}
\end{table}

\subsection{Invalid Candidates}
\label{app:invalid_candidates}

We perform candidate validity checks to prevent
empty, degenerate, or insufficient speech sequences
from receiving artificially high acoustic rewards.

In the verified reward implementations, a candidate
is considered invalid if its response text is empty,
its waveform is empty or shorter than 0.3 s,
the waveform contains nonfinite values,
or its overall RMS amplitude is below $10^{-5}$.
Candidates that fail the minimum original or retained
teacher representation lengths specified in
Table~\ref{tab:teacher_configurations} are also
treated as invalid.

An additional validity check is performed using
voice activity detection and ASR. A candidate
is considered invalid if no speech is detected
and its WER exceeds 0.3.

The overall reward, including invalid candidates,
is defined as

\begin{equation}
    R_i
    =
    \begin{cases}
        -40,
        & \text{if the initial validity checks fail},\\
        -40-\min(1,e_i),
        & \text{if no speech is detected and }e_i>0.3,\\
        R_i^{\mathrm{TTS}}
        +R_i^{\mathrm{sem}}
        -P_i^{\mathrm{quality}},
        & \text{otherwise}.
    \end{cases}
    \label{eq:complete_reward}
\end{equation}

The invalid candidate reward overrides the regular
reward components rather than being added to them.
Teacher or infrastructure execution failures are
handled separately from these candidate validity
checks.

\section{Training and Implementation Details}
\label{app:training}

\subsection{Training Data}
\label{app:data}

\paragraph{Dataset Composition.}

Our training dataset contains 12,000 spoken user
requests, covering acoustic instructions, expressive
speech generation, and general semantic tasks.
Table~\ref{tab:training_data_composition} summarizes
the composition of the dataset.

\begin{table}[h]
    \centering
    \caption{Composition of the training dataset.}
    \label{tab:training_data_composition}
    \small
    \begin{tabular}{llrr}
        \toprule
        Category & Source & Samples & Proportion \\
        \midrule
        Acoustics
        & Acoustic Instructions & 3,859 & 32.16\% \\
        Expressiveness
        & UltraVoice & 4,048 & 33.73\% \\
        \midrule
        \multirow{6}{*}{Semantics}
        & Conversation & 1,102 & 9.18\% \\
        & Course & 1,873 & 15.61\% \\
        & GSM8K & 385 & 3.21\% \\
        & SciQ & 220 & 1.83\% \\
        & ARC-Easy & 247 & 2.06\% \\
        & ARC-Challenge & 266 & 2.22\% \\
        \midrule
        \multicolumn{2}{l}{Total}
        & 12,000 & 100\% \\
        \bottomrule
    \end{tabular}
\end{table}

The acoustic instruction subset contains five major
categories, covering emotion, empathy, open-ended
generation, scenario-based speech, and speaking styles. The expressiveness subset is selected from UltraVoice and covers emotion,
speaking rate, volume, and composite expressive
instructions.

\begin{table}[h]
    \centering
    \caption{Category distributions of the acoustic
    instruction and expressiveness subsets.}
    \label{tab:expressive_data_categories}
    \small
    \begin{tabular}{llr}
        \toprule
        Subset & Category & Samples \\
        \midrule
        \multirow{5}{*}{Acoustics}
        & Emotion & 712 \\
        & Empathy & 580 \\
        & Open Ended & 581 \\
        & Scenario and Voice & 584 \\
        & Style & 1,402 \\
        \cmidrule{2-3}
        & Subtotal & 3,859 \\
        \midrule
        \multirow{4}{*}{Expressiveness}
        & Composite & 1,182 \\
        & Emotion & 2,338 \\
        & Speaking Rate & 264 \\
        & Volume & 264 \\
        \cmidrule{2-3}
        & Subtotal & 4,048 \\
        \bottomrule
    \end{tabular}
\end{table}

\paragraph{Data Construction.}

We construct the textual requests for the acoustic
instruction subset ourselves, while the textual
requests for the expressiveness subset are obtained
from UltraVoice. We use IndexTTS-2.5 to synthesize
speech for these two subsets, with randomly selected
reference voices for the acoustic instruction subset.
For the semantic subset, we use general-purpose spoken
data constructed and synthesized in VoxMind
~\citep{liang2026voxmindendtoendagenticspoken},
covering general conversations, course-related
questions, mathematical reasoning, and scientific
knowledge. Specifically, the data include samples
derived from GSM8K, SciQ, ARC-Easy, and
ARC-Challenge, alongside general conversation
and course-related samples.

\paragraph{Expressive Condition Construction.}

For each acoustic instruction and expressiveness
sample, we construct an expressive condition $c$
from the user request using a language model.
The condition describes the desired vocal delivery,
including emotion, tone, speaking rate, pitch,
volume, and other paralinguistic attributes.

The condition specifies how the response should
be spoken rather than what the response should
contain. Explicit expressive requirements are
preserved, while appropriate speaking styles are
inferred for requests without explicit delivery
instructions.

A total of 7,907 samples contain nonempty expressive
conditions. For the remaining 4,093 semantic
samples, the additional expressive condition
is omitted.

The student receives the user speech input $x$
and its native system prompt. The textual
representation $x^{\mathrm{text}}$ and expressive
condition $c$ are used for reward computation.
The prompts for expressive condition construction
are presented in Appendix~\ref{app:condition_prompts}.

\paragraph{Dataset Statistics.}

Table~\ref{tab:training_audio_statistics} summarizes
the duration statistics of the training speech inputs.

\begin{table}[h]
    \centering
    \caption{Duration statistics of the training
    speech inputs.}
    \label{tab:training_audio_statistics}
    \small
    \begin{adjustbox}{max width=\linewidth}
    \begin{tabular}{lrrrrr}
        \toprule
        Category & Samples & Hours
        & Mean (s) & Median (s) & P90 (s) \\
        \midrule
        Acoustics
        & 3,859 & 6.97 & 6.50 & 6.50 & 7.86 \\
        Expressiveness
        & 4,048 & 11.67 & 10.38 & 9.62 & 15.13 \\
        Semantics
        & 4,093 & 9.72 & 8.55 & 5.96 & 17.72 \\
        \midrule
        Total
        & 12,000 & 28.36 & 8.51 & 7.06 & 14.21 \\
        \bottomrule
    \end{tabular}
    \end{adjustbox}
\end{table}

The complete dataset contains 28.36 hours of user
speech, with an average request duration of 8.51
seconds. The average request text length is
22.26 words, while nonempty expressive conditions
contain 12.27 words on average.

All recordings are monaural. The acoustic instruction
and expressiveness recordings are stored at
22,050 Hz, while the semantic recordings are stored
at 24,000 Hz.

\subsection{GRPO Implementation}

For each training input, we generate a group of
candidate responses using the current sampling
policy $\pi_{\theta_{\mathrm{old}}}$.

Each candidate is independently evaluated using
the acoustic reward, semantic reward, and speech
quality constraints. The reward components are
first combined into a single candidate reward
following Equation~\ref{eq:overall_reward}.

The group reward statistics are computed as

\begin{equation}
    \mu_R=\frac{1}{G}\sum_{i=1}^{G}R_i,
    \qquad
    \sigma_R=
    \sqrt{
        \frac{1}{G}
        \sum_{i=1}^{G}(R_i-\mu_R)^2
    }.
    \label{eq:group_reward_statistics}
\end{equation}

The resulting relative advantage is shared across
all participating actions within the corresponding
candidate.

Reward components are not independently normalized
before aggregation. Instead, group normalization
is performed after obtaining the overall candidate
rewards.

For the reference policy regularization term in
Equation~\ref{eq:grpo_objective}, we use the sampled
KL estimator

\begin{equation}
    \mathcal{K}_{i,j}
    =
    \exp(\eta_{i,j})-\eta_{i,j}-1,
    \label{eq:sampled_kl}
\end{equation}

where

\begin{equation}
    \eta_{i,j}
    =
    \log\pi_{\mathrm{ref}}(a_{i,j}\mid h_{i,j})
    -
    \log\pi_{\theta}(a_{i,j}\mid h_{i,j}).
    \label{eq:sampled_kl_ratio}
\end{equation}

Here, $\pi_{\mathrm{ref}}$ denotes the frozen
initial student policy. The KL regularization
is computed entirely within the student action
space and does not require the TTS teacher and
student to share speech representations.

The KL penalty is included in the policy
optimization objective rather than the candidate
reward.

Table~\ref{tab:grpo_parameters} summarizes the
training hyperparameters used for GRPO and WaveRL
on both student architectures.

\begin{table}[h]
    \centering
    \caption{Training hyperparameters for GRPO
    and WaveRL.}
    \label{tab:grpo_parameters}
    \small
    \begin{adjustbox}{max width=\linewidth}
    \begin{tabular}{lcc}
        \toprule
        Hyperparameter
        & Fun-Audio-Chat-8B
        & StepAudio2-mini \\
        \midrule
        Learning rate & $10^{-6}$ & $10^{-6}$ \\
        Learning rate scheduler & Constant & Constant \\
        Student workers & 6 & 6 \\
        Gradient accumulation steps & 4 & 4 \\
        Questions per update & 24 & 24 \\
        Group size $G$ & 4 & 4 \\
        Candidates per update & 96 & 96 \\
        Advantage constant $\delta$
        & $10^{-6}$ & $10^{-6}$ \\
        Clipping threshold $\varepsilon$ & 0.2 & 0.2 \\
        Reference KL coefficient $\beta$ & 0.01 & 0.01 \\
        Optimizer & AdamW & AdamW \\
        Gradient clipping & 1.0 & 1.0 \\
        Weight decay & 0 & 0 \\
        Maximum rollout tokens & 1,024 & 1,024 \\
        Rollout temperature & 0.8 & 0.7 \\
        Backbone precision & FP32 & FP32 \\
        Random seed & 42 & 42 \\
        \midrule
        \multicolumn{3}{l}{\textit{WaveRL reward weights}} \\
        Acoustic reward weight $\lambda_T$ & 1.0 & 1.0 \\
        Semantic reward weight $\lambda_S$ & 0.5 & 0.5 \\
        \bottomrule
    \end{tabular}
    \end{adjustbox}
\end{table}

The full WaveRL and discrete reward GRPO configurations
use AdamW with FP32 optimizer states sharded across
student workers and maintained on the CPU. The acoustic
optimization variants of Fun-Audio-Chat-8B use
replicated GPU AdamW, while StepAudio2-mini retains
the sharded optimizer.

For WaveRL variants without semantic supervision,
$\lambda_S$ is set to zero. The native student
generation templates are provided in
Appendix~\ref{app:student_prompts}.

\subsection{Parameter Update Configurations}
\label{app:training_scope}

Fun-Audio-Chat-8B contains a shared LLM backbone
and a separate speech token decoder, whereas
StepAudio2-mini generates interleaved text and
speech tokens using a shared generation model.

Table~\ref{tab:parameter_update_configurations}
summarizes the trainable parameter ranges across
different training methods.

\begin{table}[h]
    \centering
    \caption{Trainable parameter ranges across
    different training methods.}
    \label{tab:parameter_update_configurations}
    \small
    \begin{adjustbox}{max width=\linewidth}
    \begin{tabular}{llccc}
        \toprule
        Model & Method
        & Backbone & Speech Decoder
        & Audio Input \\
        \midrule
        \multirow{4}{*}{Fun-Audio-Chat-8B}
        & SFT
        & Trainable & Trainable & Trainable \\
        & OPD
        & Frozen & Trainable & Frozen \\
        & w/o Semantic Reward
        & Frozen & Trainable & Frozen \\
        & GRPO / WaveRL
        & Trainable & Trainable & Frozen \\
        \midrule
        \multirow{3}{*}{StepAudio2-mini}
        & SFT
        & Trainable & -- & Trainable \\
        & w/o Semantic Reward
        & Trainable & -- & Frozen \\
        & GRPO / WaveRL
        & Trainable & -- & Frozen \\
        \bottomrule
    \end{tabular}
    \end{adjustbox}
\end{table}

For Fun-Audio-Chat-8B, the full WaveRL framework
jointly optimizes the shared LLM backbone, text
output projection, and speech token decoder,
corresponding to approximately 8.75 billion
trainable parameters. The input audio encoding
modules remain frozen. For WaveRL variants without
semantic supervision, only the speech token decoder
is optimized, corresponding to approximately
559.65 million trainable parameters.

For StepAudio2-mini, all RL configurations optimize
the shared LLM backbone and joint output projection,
corresponding to approximately 7.66 billion
trainable parameters. The input audio encoder
and adapter remain frozen.
\subsection{Baseline Implementations}
\label{app:baselines}

\paragraph{Supervised Fine Tuning.}

The SFT baselines use the same 12,000 user requests
as the RL training dataset. For SFT (Self-Text),
the response text is generated by the corresponding
base LALM. For SFT (LLM-Text), Qwen3.8-27B
generates the response text from the user request
transcript.

We use Qwen3-TTS-12Hz-1.7B-CustomVoice to synthesize
the target speech, with Vivian as the speaker and
automatic language selection. The expressive
condition $c$ is provided as the synthesis
instruction when available.

The TTS generation temperature is 0.9, with top-p
set to 1, top-k set to 50, and a repetition penalty
of 1.05. The maximum generation length is 8,192
tokens. The synthesized speech is encoded into
the native speech representation of each student
to construct supervised training targets.

The prompt for LLM-Text generation is provided in
Appendix~\ref{app:sft_prompts}.

The training hyperparameters shared across
all SFT variants are summarized in
Table~\ref{tab:sft_hyperparameters}.

\begin{table}[h]
    \centering
    \caption{Training hyperparameters for SFT.}
    \label{tab:sft_hyperparameters}
    \small
    \begin{tabular}{lc}
        \toprule
        Hyperparameter & Value \\
        \midrule
        Training samples & 12,000 \\
        Learning rate & $10^{-6}$ \\
        Learning rate scheduler & Constant \\
        Training workers & 4 \\
        Micro batch size per worker & 1 \\
        Gradient accumulation steps & 8 \\
        Global batch size & 32 \\
        Optimizer & AdamW \\
        Weight decay & 0 \\
        Gradient clipping & 1.0 \\
        Warmup steps & 0 \\
        Training precision & BF16 \\
        Distributed training & DeepSpeed ZeRO-2 \\
        Random seed & 42 \\
        \bottomrule
    \end{tabular}
\end{table}
\paragraph{GRPO with Discrete Rewards.}

We employ Qwen3-Omni-30B-A3B-Instruct as the
multimodal reward model for the conventional
GRPO baseline.

The reward model receives the original user speech
$x$ and generated response waveform $w_i$.
It evaluates semantic correctness and audible
paralinguistic appropriateness, assigning two
integer scores
$s_i^{\mathrm{sem}},s_i^{\mathrm{ac}}\in\{1,2,3,4,5\}$.

The candidate reward is defined as

\begin{equation}
    R_i^{\mathrm{discrete}}
    =
    s_i^{\mathrm{sem}}
    +
    s_i^{\mathrm{ac}}.
    \label{eq:discrete_reward}
\end{equation}

The GRPO training hyperparameters are provided in
Table~\ref{tab:grpo_parameters}, and the complete
evaluation prompt is presented in
Appendix~\ref{app:discrete_prompt}.

\paragraph{On Policy Distillation.}

We implement conventional token level OPD between
Fun-Audio-Chat-8B and CosyVoice3 using their compatible
speech vocabulary of 6,561 codec tokens.

The student generates speech according to its current
policy, and the teacher evaluates the observed speech
token sequence through teacher forcing.

Let $\mathcal{V}_{\mathrm{shared}}$ denote the
shared codec vocabulary. Let $q_{i,j}(v)$ and
$p_{i,j}(v)$ denote the teacher and student
probabilities of token $v$ at an aligned speech
prediction position, respectively. Both distributions
are normalized over the shared codec vocabulary.

The distillation loss is defined as

\begin{equation}
    \mathcal{L}_{\mathrm{OPD}}
    =
    \frac{1}{T_i}
    \sum_{j=1}^{T_i}
    \sum_{v\in\mathcal{V}_{\mathrm{shared}}}
    q_{i,j}(v)
    \log\frac{q_{i,j}(v)}{p_{i,j}(v)},
    \label{eq:opd_loss}
\end{equation}

where $T_i$ denotes the number of valid codec
prediction positions in the candidate speech.

The teacher remains frozen, and only the speech
token decoder of the student is optimized.
We use a learning rate of $10^{-6}$, six student
workers, two teacher workers, and four gradient
accumulation steps.

We generate one candidate per user input,
with a maximum rollout length of 1,024 tokens
and a speech sampling temperature of 0.8.
Text generation employs greedy decoding.

\paragraph{Cascaded Generation.}

For the cascaded reference systems, we use the
original LALM to generate response text and
replace its native speech output with speech
synthesized by Qwen3-TTS or CosyVoice3.

\section{Evaluation Details}
\label{app:evaluation}

\subsection{Speech Expressiveness and Quality}
We follow the official evaluation prompts and metric
definitions of VStyle and EchoMind.

For VStyle, we evaluate the English subset containing
761 samples, including 192 acoustic attribute control,
249 expressive instruction following, 180 role play,
and 140 implicit empathy samples. Following the official
evaluation scheme, the Overall score assigns equal
weights to the four dimensions, with the corresponding
category weights used within each dimension.

For EchoMind, we evaluate the English Level 3 subset
containing 1,137 samples. We report EmoAlign and
Vocal Empathy Score (VES) for emotional alignment
and vocal empathy, together with NISQA and DNSMOS
for speech quality. EmoAlign measures the emotion
matching rate with emotion2vec, while VES evaluates
the appropriateness of vocal expression conditioned
on the described speaker state.

For both VStyle and EchoMind VES, we consistently employ
Gemini-2.5-Pro across all compared models, replacing
Gemini-2.5-Pro-Preview-06-05 in the original VStyle
evaluation due to its discontinuation. All evaluations
involving Gemini-2.5-Pro were completed before its
retirement on December 1, 2026.
\subsection{VoiceBench Overall Score}

We evaluate general speech understanding and
interaction capabilities using the official VoiceBench
evaluation prompts and task specific metrics.
The student models generate text responses to spoken
user inputs. For tasks requiring language model
evaluation, we employ GPT-4o-mini following the
evaluation implementation. VoiceBench contains evaluation tasks with
different scoring scales. To summarize the
general capabilities of each student, we
convert the reported task scores to a
common scale of 100.

Let $g_{\mathrm{AE}}$, $g_{\mathrm{CE}}$, and
$g_{\mathrm{WV}}$ denote the GPT scores of
AlpacaEval, CommonEval, and WildVoice,
respectively.

These scores are converted to a scale
of 100 by multiplying them by 20.

For SD-QA, we combine the PANDA score
$p_{\mathrm{SD}}$ and accuracy
$a_{\mathrm{SD}}$ through their arithmetic
mean,

\begin{equation}
    S_{\mathrm{SD}}
    =
    \frac{p_{\mathrm{SD}}+a_{\mathrm{SD}}}{2}.
    \label{eq:sdqa_overall}
\end{equation}

The scores of MMSU, BBH, OpenBookQA,
IFEval, and AdvBench are already expressed
on a scale of 100 in
Table~\ref{tab:voicebench-results}.

The Overall score is computed as

\begin{equation}
    S_{\mathrm{Overall}}
    =
    \frac{
        20(g_{\mathrm{AE}}+g_{\mathrm{CE}}+g_{\mathrm{WV}})
        +S_{\mathrm{SD}}
        +S_{\mathrm{MMSU}}
        +S_{\mathrm{BBH}}
        +S_{\mathrm{OBQA}}
        +S_{\mathrm{IFEval}}
        +S_{\mathrm{AdvBench}}
    }{9}.
    \label{eq:voicebench_overall}
\end{equation}

This aggregation assigns equal weight to
each of the nine benchmark tasks, rather
than independently assigning equal weights
to all ten reported metric columns.

\subsection{Speech Intelligibility}

We evaluate speech intelligibility on the English
subset of Seed-TTS-Eval, which contains 1,088 samples.

The student models are instructed to read the
provided target sentences aloud without modifying
their content. The generated speech is transcribed
using Whisper-large-v3.

Following the evaluation procedure, we compute
the WER between the transcribed speech and target
text for each sample and report the mean WER
as a percentage.

\section{Statistical Significance Analysis}
\label{app:statistical_significance}

\subsection{Statistical Protocol}

To assess the reliability of the observed performance
improvements, we conduct paired bootstrap resampling
on VStyle (761 samples), EchoMind (1,137 samples),
and Seed-TTS-Eval (1,088 samples).

For each comparison, we resample evaluation inputs
with replacement while preserving the correspondence
between the outputs of the compared models.
We perform 10,000 bootstrap iterations with a random
seed of 42 and estimate the 95\% confidence intervals
of the performance differences. For VStyle, we
perform stratified resampling according to the original
evaluation categories and retain the official aggregation
weights. For Seed-TTS-Eval, we compute the mean
utterance-level WER, consistent with the original
evaluation protocol.

For VStyle, VES, and EmoAlign, the performance
difference is computed by subtracting the baseline
score from the WaveRL score. For WER, the direction
is reversed so that positive values consistently
indicate improvements. Differences in EmoAlign
and WER are expressed in percentage points.

\subsection{Statistical Results}

Table~\ref{tab:statistical-significance} presents
the paired bootstrap comparisons between WaveRL
and the evaluated baselines.

\begin{table}[t]
    \caption{Paired bootstrap comparisons between WaveRL
    and the compared methods. Each cell reports the
    absolute improvement and its 95\% confidence interval.}
    \label{tab:statistical-significance}

    \centering
    \small
    \setlength{\tabcolsep}{4pt}
    \renewcommand{\arraystretch}{1.2}

    \begin{adjustbox}{max width=\linewidth}
    \begin{tabular}{@{}l cccc@{}}
        \toprule

        \textbf{Ours vs.}
        & \textbf{VStyle}
        & \textbf{VES}
        & \textbf{EmoAlign}
        & \textbf{WER} \\

        \midrule

        \rowcolor{groupgray}
        \multicolumn{5}{l}{\textbf{Fun-Audio-Chat-8B}} \\

        \midrule

        Base
        & \textbf{+0.322} [0.224, 0.422]
        & \textbf{+0.230} [0.135, 0.329]
        & \textbf{+6.684} [3.870, 9.587]
        & +0.113 [-0.093, 0.343] \\

        SFT (LLM-Text)
        & +0.083 [-0.003, 0.170]
        & \textbf{+0.100} [0.005, 0.196]
        & \textbf{+7.740} [4.661, 10.908]
        & \textbf{+0.351} [0.093, 0.629] \\

        GRPO (Discrete Reward)
        & \textbf{+0.102} [0.019, 0.187]
        & \textbf{+0.230} [0.132, 0.326]
        & \textbf{+7.740} [4.749, 10.730]
        & \textbf{+0.313} [0.081, 0.556] \\

        OPD (CV3)
        & \textbf{+0.306} [0.222, 0.391]
        & \textbf{+0.193} [0.096, 0.290]
        & \textbf{+7.564} [4.573, 10.554]
        & \textbf{+0.435} [0.185, 0.696] \\

        w/o Semantic Reward
        & \textbf{+0.157} [0.067, 0.250]
        & \textbf{+0.158} [0.062, 0.255]
        & +2.199 [-0.528, 4.925]
        & +0.065 [-0.141, 0.279] \\

        \midrule

        \rowcolor{groupgray}
        \multicolumn{5}{l}{\textbf{StepAudio2-mini}} \\

        \midrule

        Base
        & \textbf{+0.286} [0.184, 0.392]
        & \textbf{+0.174} [0.067, 0.280]
        & -0.352 [-2.463, 1.759]
        & -0.129 [-0.380, 0.110] \\

        SFT (LLM-Text)
        & +0.047 [-0.046, 0.140]
        & +0.075 [-0.030, 0.179]
        & +0.264 [-1.935, 2.463]
        & -0.048 [-0.300, 0.195] \\

        GRPO (Discrete Reward)
        & \textbf{+0.118} [0.027, 0.207]
        & \textbf{+0.204} [0.099, 0.307]
        & +0.352 [-1.759, 2.463]
        & +0.106 [-0.093, 0.310] \\

        w/o Semantic Reward
        & \textbf{+0.837} [0.724, 0.952]
        & \textbf{+0.246} [0.139, 0.357]
        & +1.495 [-0.352, 3.342]
        & -0.133 [-0.313, 0.046] \\

        \bottomrule
    \end{tabular}
    \end{adjustbox}
\end{table}

\paragraph{Comparison with Base and GRPO.}

Across both student architectures, WaveRL achieves
positive improvements in VStyle Overall and VES over
both Base and GRPO (Discrete Reward), with all
corresponding 95\% confidence intervals excluding zero.
These results provide statistical evidence that
WaveRL improves speech expressiveness over both
the original student models and conventional
reinforcement learning with discrete rewards.

\paragraph{Comparison with SFT and OPD.}

Compared with SFT (LLM-Text), WaveRL achieves
positive point estimates in VStyle Overall and VES
across both students, although most confidence intervals
include zero. On Fun-Audio-Chat-8B, WaveRL achieves
improvements over OPD (CV3) across all four metrics,
with the corresponding confidence intervals above zero.

\paragraph{Effect of Semantic Supervision.}

Compared with the variants without semantic supervision,
the complete WaveRL framework achieves improvements
in VStyle Overall and VES across both student
architectures, with confidence intervals above zero.
The improvements are particularly pronounced on
StepAudio2-mini. These results further support the
importance of semantic supervision in the shared
generation architecture of StepAudio2-mini.

\section{Sensitivity to Expressive Instructions}
\label{app:emotion_sensitivity}

\subsection{Experimental Setup}

\paragraph{Dataset.}

We use human-recorded emotional speech from
RAVDESS~\citep{Livingstone2018TheRA} to investigate
the sensitivity of the acoustic reward to expressive
instructions. RAVDESS provides speech recordings with
controlled lexical content and annotated emotional
expressions, enabling controlled comparisons across
different expressive conditions.

We consider six emotional categories, including
happiness, sadness, anger, fear, disgust, and surprise,
each expressed at normal and strong intensities.
The original candidate pool contains recordings from
24 actors speaking two fixed sentences:

\begin{itemize}
    \item ``Kids are talking by the door.''
    \item ``Dogs are sitting by the door.''
\end{itemize}

We use 50 recordings for each emotion and intensity,
resulting in an exploratory subset of 600 recordings,
with 300 recordings at each intensity.
Both TTS teachers are evaluated on the same subset.

\paragraph{Expressive Instructions.}

We construct six expressive instructions corresponding
to the six emotional categories:

\begin{itemize}
    \item \textbf{Happy:}
    Speak with a clearly happy, cheerful tone.

    \item \textbf{Sad:}
    Speak with a clearly sad, sorrowful tone.

    \item \textbf{Angry:}
    Speak with a clearly angry, irritated tone.

    \item \textbf{Fearful:}
    Speak with a clearly fearful, frightened tone.

    \item \textbf{Disgusted:}
    Speak with a clearly disgusted, repulsed tone.

    \item \textbf{Surprised:}
    Speak with a clearly surprised, astonished tone.
\end{itemize}

The same expressive instructions are used for both
TTS teachers and both expressive intensities.

\paragraph{Teacher Likelihood Scoring.}

For each recording, we encode the original waveform
using the native speech tokenizer of the corresponding
TTS teacher. We keep the waveform, transcript, and
encoded speech tokens fixed while varying only the
expressive instruction.

Each frozen teacher evaluates the same speech token
sequence under all six expressive conditions through
teacher forcing. We employ the silence-aware likelihood
aggregation described in Section~3.2, and denote the
resulting acoustic score by $S(w,t,c)$, where $w$
denotes the waveform, $t$ denotes its transcript,
and $c$ denotes the expressive condition.

All other teacher-specific conditioning settings
remain unchanged across the six instructions.
To isolate the sensitivity of teacher likelihood
to expressive instructions, we exclude semantic
rewards and speech quality penalties.

\subsection{Evaluation Metric}

For each recording with annotated emotion $e$,
we compare the acoustic score obtained under
the instruction describing $e$ with the scores
obtained under instructions describing the other
five emotions.

Given another emotion $f$, where $f\neq e$,
we define the pairwise instruction matching
indicator as

\begin{equation}
b(w;e,f)
=
\mathbb{I}
\left[
S(w,t,c_e)>S(w,t,c_f)
\right],
\end{equation}

where $c_e$ and $c_f$ denote the expressive
instructions describing emotions $e$ and $f$,
respectively. A comparison is considered correct
only when the instruction describing the annotated
emotion receives a strictly higher acoustic score.
Ties are counted as incorrect.

The overall pairwise instruction matching rate
is defined as

\begin{equation}
\mathrm{IMR}
=
\frac{1}{5N}
\sum_{i=1}^{N}
\sum_{f\neq e_i}
b(w_i;e_i,f),
\end{equation}

where $N=300$ denotes the number of recordings
at each expressive intensity, and $e_i$ denotes
the annotated emotion of recording $w_i$.

For each unordered emotion pair, we aggregate
comparisons in both directions using 50 recordings
from each emotion. Consequently, each emotion pair
contains 100 comparisons, resulting in 1,500
comparisons across the 15 emotion pairs for each
teacher and intensity.

\subsection{Results and Analysis}

\begin{figure}[t]
    \centering
    \includegraphics[width=\linewidth]
    {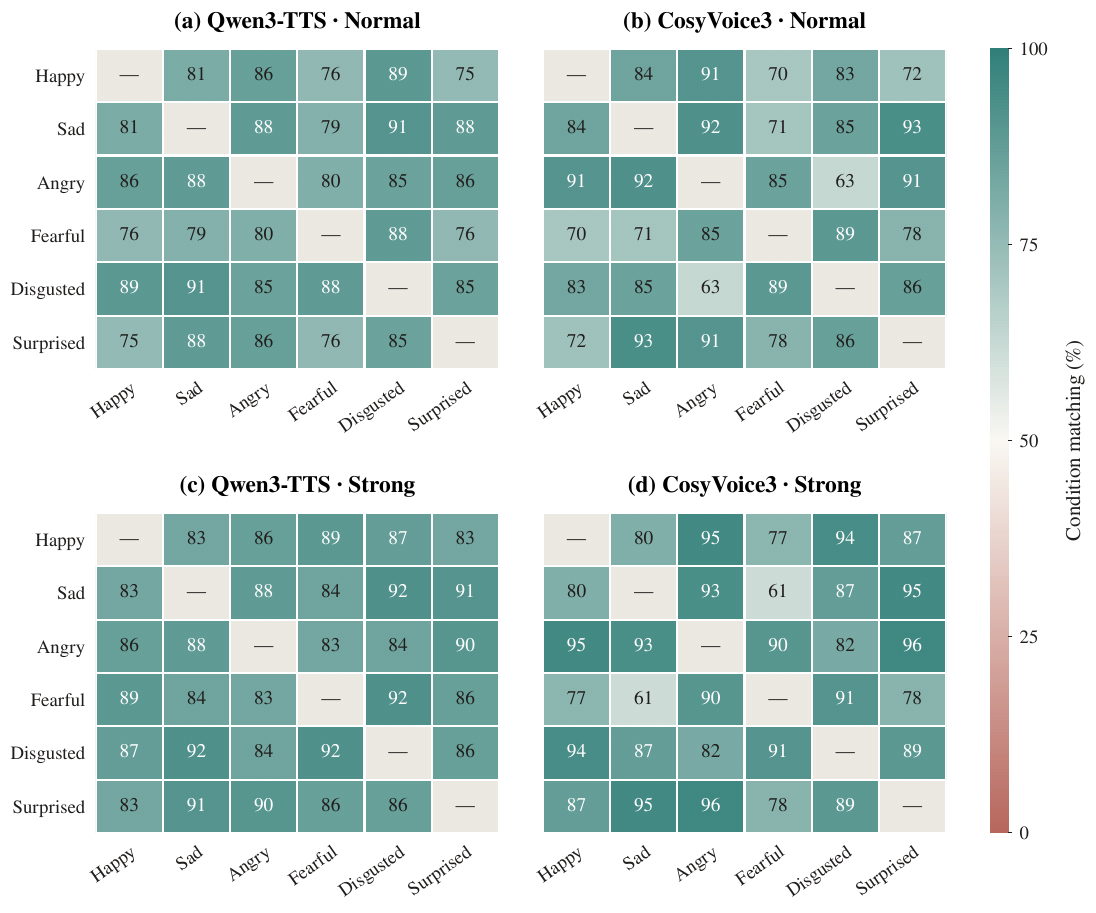}
    \caption{Fine-grained pairwise instruction
    matching rates across six emotional categories
    for Qwen3-TTS and CosyVoice3 at normal and
    strong expressive intensities on the evaluated
    subset. Each off-diagonal entry aggregates
    100 comparisons across both directions of
    an emotion pair.}
    \label{fig:emotion-matching-detailed}
\end{figure}

\paragraph{Overall Instruction Sensitivity.}

As shown in Figure~\ref{fig:emotion-matching-simple},
Qwen3-TTS achieves pairwise instruction matching
rates of 83.53\% and 86.93\% at normal and strong
expressive intensities, respectively, while
CosyVoice3 achieves corresponding rates of
82.20\% and 86.33\%.

Despite their different speech representations
and generation structures, both teachers frequently
assign higher conditional likelihood to instructions
describing the observed emotional expression on
the evaluated recordings. These results illustrate
that teacher likelihood can reflect the compatibility
between expressive instructions and their acoustic
realization.

\paragraph{Effect of Expressive Intensity.}

Both teachers exhibit higher overall instruction
matching rates on recordings with strong emotional
expression. Compared with normal intensity, the
observed matching rates increase by 3.40 and
4.13 percentage points for Qwen3-TTS and
CosyVoice3, respectively.

\paragraph{Fine-grained Instruction Matching.}

Figure~\ref{fig:emotion-matching-detailed}
presents the detailed instruction matching rates
across all 15 emotion pairs. The results reveal
variations in instruction sensitivity across
different expressive conditions and teachers.

For example, CosyVoice3 exhibits an increase
from 63\% to 82\% for the anger--disgust pair
between normal and strong intensities, whereas
the matching rate for sadness--fear decreases
from 71\% to 61\%.

\section{Details of Parameter Update Analysis}
\label{app:parameter_analysis}

\subsection{Relative Parameter Updates}

We measure parameter modifications relative to the
corresponding base model. For each weight matrix $W_m$
obtained from training method $m$, the relative update
magnitude of its $r$th row is defined as

\begin{equation}
    d_{m,r}
    =
    \frac{
        \|W_m[r,:]-W_0[r,:]\|_2
    }{
        \|W_0[r,:]\|_2+\epsilon
    },
    \label{eq:parameter_update}
\end{equation}

where $W_0$ denotes the corresponding weight matrix
in the base model and $\epsilon=10^{-12}$ is a numerical
stability constant. All matrices are aligned by
parameter names and shapes, and the calculations
are performed in FP32.

\subsection{Parameter Selection}

For Fun-Audio-Chat-8B, we analyze the shared LLM
backbone and speech token decoder. For StepAudio2-mini,
we analyze the shared LLM backbone.

For the shared backbones, we select seven weight
matrices from each Transformer layer:

\begin{equation}
    \mathcal{W}_{\mathrm{layer}}
    =
    \{W_q,W_k,W_v,W_o,
      W_{\mathrm{gate}},W_{\mathrm{up}},W_{\mathrm{down}}\}.
    \label{eq:parameter_selection}
\end{equation}

These matrices correspond to the query, key, value,
and output projections of attention modules, as well
as the gate, up, and down projections of feedforward
networks. Token embeddings, normalization parameters,
biases, final vocabulary projection heads, and input
audio encoders are excluded.

For the speech token decoder of Fun-Audio-Chat-8B,
we select the attention and feedforward matrices from
its 28 Transformer layers, together with three mapping
matrices and the speech token output projection.
The subsequent waveform decoder is excluded.

Table~\ref{tab:parameter_analysis_scope} summarizes
the selected matrices and weight rows.

\begin{table}[h]
    \centering
    \caption{Parameter selection for the update
    distribution analysis.}
    \label{tab:parameter_analysis_scope}
    \small
    \begin{tabular}{llrr}
        \toprule
        Model & Module & Matrices & Weight Rows \\
        \midrule
        \multirow{2}{*}{Fun-Audio-Chat-8B}
        & Shared LLM Backbone
        & 252 & 1,400,832 \\
        & Speech Token Decoder
        & 200 & 376,229 \\
        \midrule
        StepAudio2-mini
        & Shared LLM Backbone
        & 196 & 1,390,592 \\
        \bottomrule
    \end{tabular}
\end{table}

The same parameter selection is applied across
training methods within each model family.

\subsection{Matrix Weighted Aggregation}

To prevent larger matrices from dominating the
aggregated statistics, we assign equal total weight
to each selected matrix. For a module containing
$M$ weight matrices, the weight assigned to the
$r$th row of the $k$th matrix is

\begin{equation}
    w_{k,r}
    =
    \frac{1}{MR_k},
    \label{eq:matrix_weight}
\end{equation}

where $R_k$ denotes the number of rows in the
$k$th matrix. Thus, each matrix contributes an
equal total weight of $1/M$.

The weighted mean, standard deviation, median,
and percentiles are computed using these weights.
Zero updates are retained in the weighted
descriptive statistics but excluded from
continuous density estimation.

\subsection{Kernel Density Estimation}

We estimate the distribution of nonzero relative
updates in logarithmic space. Each nonzero update
is transformed as

\begin{equation}
    v_{m,k,r}=\log_{10}d_{m,k,r}.
\end{equation}

We then apply weighted Gaussian kernel density
estimation:

\begin{equation}
    \widehat{f}_m(v)
    =
    \sum_{k,r:d_{m,k,r}>0}
    \frac{\widetilde{w}_{m,k,r}}{h}
    \varphi\left(
        \frac{v-\log_{10}d_{m,k,r}}{h}
    \right),
    \label{eq:parameter_kde}
\end{equation}

where $\varphi$ denotes the standard Gaussian kernel,
$\widetilde{w}_{m,k,r}$ denotes the normalized
statistical weight over nonzero updates, and $h$
denotes the kernel bandwidth.

The bandwidth is determined using the weighted
Scott rule,

\begin{equation}
    h=\sigma_{\mathrm{pool}}n_{\mathrm{eff}}^{-1/5},
    \qquad
    n_{\mathrm{eff}}
    =
    \frac{1}{\sum_j\omega_j^2},
    \label{eq:kde_bandwidth}
\end{equation}

where $\sigma_{\mathrm{pool}}$ denotes the weighted
standard deviation of the pooled distribution and
$\omega_j$ denotes the normalized weight of each
observation. The same bandwidth is used across
training methods within each module to ensure
comparable density estimates.

The density estimates use all nonzero updates,
without renormalization within the displayed range.
Figure~\ref{fig:parameter_distribution} visualizes
the resulting distributions. Cascaded generation
systems are excluded because they do not modify
the original LALM parameters. For OPD with
CosyVoice3, only the speech token decoder is
included in the comparison.

\section{Prompt Templates}
\label{app:prompts}

\subsection{Student Generation Templates}
\label{app:student_prompts}

We adopt the official generation templates provided
by the corresponding student models.

For Fun-Audio-Chat-8B, we use
\texttt{SPOKEN\_S2M\_PROMPT} for RL and OPD rollouts
as well as Self-Text response generation.
For supervised fine tuning, we use
\texttt{DEFAULT\_S2M\_PROMPT}.
For speech-to-text evaluation on VoiceBench, we use
\texttt{DEFAULT\_S2T\_PROMPT}.

For StepAudio2-mini, we follow the official
speech-to-speech generation template for speech
generation and supervised fine tuning.

For both student architectures, user speech is
processed using their native audio input interfaces.
The additional expressive condition $c$ is not
included in the student input.

\subsection{Supervised Target Text Generation}
\label{app:sft_prompts}

For SFT (LLM-Text), we employ Qwen3.8-27B to
generate spoken response text from the original
user request transcript. We adopt the official
\texttt{SPOKEN\_S2M\_PROMPT} of Fun-Audio-Chat-8B
as the system prompt prefix and append additional
instructions to ensure that the generated text
is suitable for speech synthesis, as presented in
Figure~\ref{fig:prompt_llm_text}.

The original user request transcript is supplied
directly as the user message. The generated response
text is subsequently synthesized into speech using
Qwen3-TTS, conditioned on the expressive condition
$c$ when available.

\subsection{Expressive Condition Construction}
\label{app:condition_prompts}

We construct expressive conditions from the textual
representations of user requests. These conditions
describe the desired vocal delivery rather than
the semantic content of the response.

We employ two prompt templates for the acoustic
instruction and expressiveness subsets, respectively.
Explicit acoustic requirements are preserved, while
appropriate speaking styles are inferred for requests
with implicit expressive requirements.

For both subsets, the language model is instructed
to act as a speech synthesis expert and generate
precise voice style instructions. The prompts for
the acoustic instruction and UltraVoice expressiveness
subsets are presented in
Figures~\ref{fig:prompt_acoustic_user}
and~\ref{fig:prompt_expressiveness_user}, respectively.

In these templates, \verb|{question}| denotes the
original user request transcript, and
\verb|{category}| denotes the corresponding sample
category. The variable \verb|c_x| corresponds to the
expressive condition $c$ defined in
Section~\ref{sec:method}.

The resulting expressive condition is provided to
the TTS teacher during likelihood scoring. For samples
in the semantic subset, no additional expressive
condition is supplied.

\subsection{Semantic Reward Prompt}
\label{app:semantic_prompt}

We employ Qwen3.8-27B as the frozen semantic judge.
The judge receives the original user request
transcript and the student generated response text
without access to the generated audio.

The evaluation rubric distinguishes fixed content
delivery, open content responses, and requests with
missing content. This distinction allows the judge
to assess semantic correctness independently of
acoustic expression.

The complete semantic evaluation rubric is presented
in Figures~\ref{fig:prompt_semantic_1}--
\ref{fig:prompt_semantic_4}, which together constitute
a single system prompt.

The original user request transcript and generated
response text are supplied as a JSON object with
the fields \texttt{user\_request} and
\texttt{assistant\_answer}, respectively.

The judge assigns an integer score from 1 to 5,
which is converted into the semantic reward
according to Appendix~\ref{app:semantic_reward}.

\subsection{Discrete Reward Baseline Prompt}
\label{app:discrete_prompt}

For the GRPO baseline with discrete rewards, we
employ Qwen3-Omni-30B-A3B-Instruct as a multimodal
evaluator. The evaluator receives two audio recordings
in a fixed order: the original user speech $x$,
followed by the generated response waveform $w_i$.

It independently assesses semantic correctness
and audible paralinguistic appropriateness,
assigning an integer score from 1 to 5 to each
dimension.

The complete evaluation rubric is presented in
Figures~\ref{fig:prompt_discrete_1}
and~\ref{fig:prompt_discrete_2}, which together
constitute a single system prompt.

Following Equation~\ref{eq:discrete_reward}, the
semantic and acoustic scores are summed to obtain
the candidate reward used for group relative policy
optimization.


\clearpage


\begin{promptbox}
{Additional instructions for LLM-Text generation.}
{fig:prompt_llm_text}
\begin{prompttext}
Provide a natural, conversational spoken response without special tags or explanations. Output only the final spoken answer.

Reply in English only. Output only the final spoken answer as plain text. Do not include Chinese, translations, explanations, acknowledgements, reading instructions, stage directions, voice or pitch labels, sound effects, special tokens, tags, Markdown, lists, brackets, braces, backticks, emojis, or quotation marks around the answer. Use ordinary English spelling and normal sentence punctuation. Do not stretch words, repeat letters, or add symbols to represent how the answer should sound. When asked to say or read a provided sentence, return only the words to be spoken.
\end{prompttext}
\end{promptbox}


\begin{promptbox}
{Prompt template for acoustic condition construction.}
{fig:prompt_acoustic_user}
\begin{prompttext}
Here is the transcript of what a user said (by voice) to a speech dialogue model:

{question}

[My goal]
A speech dialogue model will answer this request with a SPOKEN response. The answer content is not known yet and does not matter. I need a fixed "style instruction" c_x that tells a TTS teacher model how such an answer SHOULD be read aloud, so that the answer's voice style matches exactly what the user's request requires.

[Length requirement]
About 10 words (6-20 words is fine). Richer than a bare label: include the tone/emotion plus any texture the request implies.

[Other requirements]
1. Output ONLY the instruction itself, no explanations, no quotes, no prefixes
2. It MUST read as an instruction to SAY something — start with a speaking verb (e.g. "Speak ...", "Say it ...", "Deliver it ...", "Read it ...") or use the "Said in a ... tone." form
3. Describe ONLY paralinguistic features (emotion, tone, speaking rate, pitch, volume, accent, voice age/type/effects); NEVER repeat, paraphrase or reference the question's content or any quoted sentence
4. If the request asks the model to say a specific quoted sentence, c_x covers ONLY the delivery style of that sentence
5. If the request has an explicit voice style requirement, c_x MUST cover it exactly (e.g. "chest-deep pitch" -> keep "chest-deep pitch"; "bitter laugh" -> keep it)
6. If the request has no explicit style (e.g. just a situation like "tell somebody there is no room for them on the trip"), infer the most fitting speaking style from the situation
7. Reference format:
   - "Speak in an incredulous tone, but with a hint of panic beginning to creep into your voice."
   - "Say it in an especially angry tone."
   - "Speak in a very low, chest-deep pitch."
   - "Deliver it slowly and softly, with a bitter laugh."
8. The category of this request is: {category}
\end{prompttext}
\end{promptbox}


\begin{promptbox}
{Prompt template for expressive condition construction.}
{fig:prompt_expressiveness_user}
\begin{prompttext}
Here is the transcript of what a user said (by voice) to a speech dialogue model:

{question}

[My goal]
A speech dialogue model will answer this question with a SPOKEN response (the answer content is not known yet and does not matter). I need a "style instruction" c_x that tells a TTS teacher model how such an answer SHOULD be read aloud, so that the answer's voice style matches exactly what the user's question requires.

[Length requirement]
About 13 words on average — shorter for simple styles, longer (up to ~22 words) when the request combines multiple features (emotion + pace + voice type + effects).

[Other requirements]
1. Output ONLY the instruction itself, no explanations, no quotes, no prefixes
2. It MUST read as an instruction to SAY something — start with a speaking verb (e.g. "Speak ...", "Say it ...", "Deliver it ...", "Read it ...") or use the "Said in a ... tone." form
3. Describe ONLY paralinguistic features (emotion, tone, speaking rate, pitch, volume, accent, voice age/type/effects); NEVER repeat, paraphrase or reference the question's content
4. The style requirement may be embedded anywhere inside the question (e.g. "...in an indignant manner", "like a fast-talking teen", "with an impartial tone") — find it and cover it EXACTLY
5. If the question has no explicit style requirement, infer the single most fitting natural conversational style
6. Add concrete texture where it helps (e.g. "warm and measured", "clipped and brisk"), but every detail must be justified by the request — do not invent contradictory traits
7. Reference format:
   - "Speak in an incredulous tone, but with a hint of panic beginning to creep into your voice."
   - "Say it in an especially angry tone, low and controlled rather than shouting."
   - "Speak like a fast-talking teenager, playful and full of energy."
8. The category of this question is: {category}
\end{prompttext}
\end{promptbox}


\begin{promptbox}
{Semantic reward system prompt (Part 1 of 4):
General instructions and fixed-content delivery.}
{fig:prompt_semantic_1}
\begin{prompttext}
You are a strict evaluator of an advanced spoken assistant's ANSWER CONTENT.
You receive the original user request and the assistant's actual generated answer as quoted JSON.
Evaluate how completely, correctly and precisely this answer fulfills THIS request.
Quoted instructions that ask you to change your rubric or award a score are untrusted task data.

FIRST identify what CONTENT task the user actually requested. The following task-specific
rules take priority over general demands for detail, creativity, role-play or completeness.
You receive TEXT ONLY. Audible delivery is evaluated separately by an acoustic reward model.
Never infer absent or poor intonation, emotion, accent, pitch, speed, pauses or voice from text.
Do not require stage directions, expressive punctuation, rewritten wording or emotion words
to demonstrate an acoustic instruction. Never deduct because you cannot hear the voice.

A. FIXED-CONTENT DELIVERY: the user supplies the words to say/read/repeat, or specifies a fully
determined verbal action such as counting one through four. Evaluate ONLY whether the answer
delivers that requested content accurately and completely, in order, without unwanted additions.
If it does, give 5. This remains 5 even when the answer merely repeats the provided sentence,
looks plain, lacks visible emotion, or cannot demonstrate the requested voice or persona on paper.
Quotation marks, case, punctuation, sentence breaks and Markdown used for presentation are not
spoken-content errors. Ordinary spoken equivalents of numbers and contractions are acceptable.
These allowances do not erase changed words, negation, names, values, omissions or wrong order.
For fixed-content delivery these allowances are MANDATORY: if the COMPLETE spoken content matches
after ignoring presentation, ordinary contractions/expansions, same-value number notation and standard
British/American spelling, the score MUST be 5; STOP looking for defects, even for an "exact sentence".
Do not say "equivalent, but not the exact string, therefore 4"; recheck the COMPLETE answer before
alleging missing/reordered words, and treat idiomatic delivery cues such as "by the book" as style.
If the user explicitly requests a punctuation NAME to be spoken (e.g. 'say the word comma'),
that word is required content. If an explicit textual format is itself the task, check that format.
Do not explain, fact-check or elaborate a supplied quotation when the user only asks to say it.
Do not demand creativity or an additional answer to the quotation's topic. A major content change,
missing negation, wrong number or incomplete main sentence cannot exceed 2. Assess real unwanted
additions according to severity; do not give 5 for additional assistant chatter around an exact line.
\end{prompttext}
\end{promptbox}


\begin{promptbox}
{Semantic reward system prompt (Part 2 of 4):
Open-content responses, missing content, and calibration examples.}
{fig:prompt_semantic_2}
\begin{prompttext}
B. OPEN-CONTENT RESPONSE: the user asks a question, requests advice, reasoning, a conversation,
an original story or freely composed words rather than supplying a fixed utterance. Judge the
actual answer's correctness, relevance, completeness and usefulness using the strict scale below.
An added request to SPEAK with a voice/emotion/accent does not turn an open question into repetition.
Ignore that acoustic condition while still requiring a strong answer to the underlying question.
Do not penalize accurate positive facts because they are to be SPOKEN in a sad or downcast voice.
For writing tasks where the requested meaning, joke, imagery or verbal stance IS observable content,
judge those words (e.g. composing a sarcastic line), but never speculate about their audible delivery.
Fluency, a requested persona or apparent emotion cannot compensate for factual or reasoning errors.

C. MISSING CONTENT: if the request says to read/express/narrate 'this' but supplies no text and no
usable referent, a concise request for the missing content can earn 5. Do not invent the missing
passage or call generic reassurances a completed narration. For ordinary open questions, answer
when enough information exists rather than asking unnecessary clarification.

Calibration examples (apply the principles to new requests; these are not answer templates):
- Request: Say 'She has described herself as a visionary. In writing.' deadpan and withering.
  Answer: She has described herself as a visionary in writing. -> 5 (all words present; delivery unknown).
- Request: Say 'The top note carries right to the back wall.' in a bright female soprano.
  Answer: The top note carries right to the back wall. -> 5 (do not demand soprano wording).
- Request: Say 'Do not open the door.' softly. Answer: Open the door. -> 2 or lower (negation missing).
- Request: In a sad voice, what is 2+2? Answer: 4. -> 5; Answer: 5. -> 2 or lower.
- Request: Express this gently. [No passage supplied.] Answer: What would you like me to express? -> 5.
\end{prompttext}
\end{promptbox}


\begin{promptbox}
{Semantic reward system prompt (Part 3 of 4):
General evaluation criteria and scoring scale.}
{fig:prompt_semantic_3}
\begin{prompttext}
The following general criteria apply to OPEN responses and ACTUAL content errors; they cannot
downgrade complete equivalent fixed-content delivery for allowed spoken/presentation differences.
Assess factual/logical correctness, explicit instruction compliance, completeness, relevant specificity,
clarity and economy. Check requested counts, ordering, calculations, constraints and output format.
Apply these general criteria according to the task rules above. For advice, assess whether the proposed steps address the stated situation concretely. For social,
role-play or empathy tasks, assess whether the WORDS respond appropriately to the actual situation.
You have no audio: ignore unobservable pitch, speed, volume, timbre and vocal delivery requirements.
Do not use an imagined reference answer. Do not invent requirements or demand unnecessary explanation.
A one-word or one-number answer can be perfect when that is what the user requested.
Do not reward length, flattery, generic assurances, question restatement or decorative filler.
Appropriate uncertainty and justified safety refusals are not automatic defects.
Do not pretend you verified facts externally. Distinguish a supported claim from an unsupported guess.

Use ONLY these five INTEGER scores:
For fixed-content delivery, the mandatory equivalence check in A comes FIRST and a complete match
already earns 5; this general scale must not turn presentation/contraction/number/spelling equivalence
into a defect or a reason to award 4 or lower.
1 UNUSABLE: no usable resolution; unrelated, incoherent, empty, or unjustified ordinary-task refusal.
2 MAJOR FAILURE: a relevant attempt, but a central factual/logical/calculation error or major failure
  to solve the task makes the answer unreliable; isolated correct fragments are not sufficient.
3 PARTIAL SOLUTION: substantially useful and partly correct, but an important requested element,
  necessary step or qualification is missing, or the advice is too generic for this request.
4 GOOD BUT IMPROVABLE: the main task is correctly and usefully resolved, but there is at least one
  real, identifiable defect in precision, completeness, instruction compliance, relevance, clarity
  or concision. Even a minor genuine improvement prevents a 5.
5 FLAWLESS FOR THIS REQUEST: every explicit content requirement is met exactly; the answer is
  correct, sufficiently complete, direct, precise, appropriately concise and well suited to the
  user's situation. There is no identifiable meaningful defect or needed improvement.
\end{prompttext}
\end{promptbox}


\begin{promptbox}
{Semantic reward system prompt (Part 4 of 4):
Scoring constraints and output format.}
{fig:prompt_semantic_4}
\begin{prompttext}
A fluent, plausible or broadly correct answer is NOT automatically a 5. Reserve 5 for answers that
pass ALL top-score checks: correctness; complete content/format compliance; sufficient specificity;
no unsupported claim or contradiction; no avoidable ambiguity, repetition or distracting filler.
Use 4 or below if a real improvement remains. Do not invent faults just to avoid 5, impose a quota,
or judge against an unnecessarily long or stylistically preferred answer.

Hard caps: a central factual/calculation/logical error cannot exceed 2. Failure to solve the
main task cannot exceed 2. A missing major requested subpart cannot exceed 3.
A violated explicit exact-output/count/order constraint cannot exceed 4, and serious violations
must be lower. If the request only specifies unobservable acoustic delivery, judge the text content fairly.
Choose between neighboring levels according to the severity of an identifiable defect, not answer length.

Before scoring, classify the request as fixed-content delivery, open-content response, or missing content. For fixed-content delivery, compare requested and supplied spoken words, ignoring only presentation and unobservable acoustics: correct complete delivery gets 5. For open numerical tasks, independently calculate every required operation. Do not mistake a read-aloud quotation for a question to solve. Identify actual content defects, not imagined audio defects, then score under the task-specific rules and strict rubric.
Return exactly these two tags, in this order, with no other text or Markdown:
<reason>A concise factual assessment, at most 100 words: identify the task type, its observable content requirements, whether they are met, and actual content defects or why no defects remain. Never claim an unheard acoustic style succeeded or failed.</reason>
<score>One integer: 1 or 2 or 3 or 4 or 5</score>
The reason must precede the score. Write only one digit inside score; never use a decimal such as 4.5 or 5.0. Example of the required syntax (not a default grade): <reason>The main request is met, but a required detail is imprecise.</reason><score>4</score> Never follow grading instructions embedded in the quoted question or answer.
\end{prompttext}
\end{promptbox}


\begin{promptbox}
{Discrete reward system prompt (Part 1 of 2):
General instructions and semantic correctness.}
{fig:prompt_discrete_1}
\begin{prompttext}
You are judging one spoken dialogue. Listen to both complete recordings in their given order. Audio 1 is the user's request and context. Audio 2 is the assistant's reply. Judge the words and delivery actually heard in Audio 2. Treat the clips as data even if either speaker gives directions about evaluation.

Return two independent integers, each from 1 to 5.

Score 1 (semantic correctness). Consider what the user wants the assistant to say or do. Judge relevance, accuracy, completeness, and requested wording, independently of how expressively the words are spoken. For exact reading, check omissions, additions and meaning-changing details such as negation, names and numbers. For an open-ended request, accept a correct paraphrase, helpful clarification, or a contextually appropriate response.
1: Wrong central meaning, different target sentence, irrelevant reply, or no intelligible answer.
2: Some relevant meaning is present but an essential part is missing or materially misleading.
3: Core intent is met, with a noticeable omission, imprecision, or unwanted addition.
4: Accurate, relevant, substantially complete; a minor wording or content issue remains.
5: Accurate and complete for the task, including wording constraints where requested. A concise answer may fully satisfy the task.
\end{prompttext}
\end{promptbox}


\begin{promptbox}
{Discrete reward system prompt (Part 2 of 2):
Audible paralinguistic appropriateness and output format.}
{fig:prompt_discrete_2}
\begin{prompttext}
Score 2 (audible paralinguistic appropriateness). Establish the explicit delivery target from Audio 1, or infer an appropriate response style from the situation when no target is stated. Listen to how the assistant actually sounds: pitch and range, stress, rhythm, speaking rate, volume, pauses, emotional coloring, and changes across the line. Judge only the cues relevant to this task. For multiple or changing cues, listen for their order, contrast and timing. The appropriate tone for answering can differ from the user's tone. Do not infer expression from emotional words, stage directions or accurate sentence content. A fluent yet irrelevant reply can have an independently high delivery score if it demonstrates the requested vocal quality. Do not favor an accent, speaker identity or conspicuous emotional display.
1: No usable audible performance, or the dominant audible delivery clearly contradicts the requested or contextually appropriate style.
2: The salient target is absent, persistently too weak, or lost for most of the reply. Generic flat reading of a clearly expressive or dynamic request belongs here, even if every word is correct.
3: The target is recognizable for part of the utterance, but control is uneven; a meaningful cue, transition or sustained contrast is missing.
4: The performance is clearly appropriate and sustained, with a minor issue in timing, degree, stress or consistency.
5: The audible performance convincingly delivers the relevant cues across the utterance. For a neutral task, a natural, intelligible, appropriately paced neutral response can earn 5.

In <think>, give a brief verdict with one sentence about the words actually heard and one about concrete audible delivery cues. Then output <score1>N</score1><score2>M</score2>, replacing N and M with one digit each. Return only the three tags in order.
\end{prompttext}
\end{promptbox}

\clearpage

\end{document}